\documentclass{aa}
\usepackage{lineno}
\nolinenumbers
\usepackage{graphicx}
\usepackage{txfonts}
\usepackage{lscape}
\usepackage{placeins}
\usepackage{xcolor}
\usepackage{amsmath}
\usepackage{enumitem}
\providecommand{\vect}[1]{\vec{#1}}

\begin{document}

\title{Vorticity of Magnetohydrodynamic Waves in a Straight Magnetic Flux Tube}
\subtitle{with a Field-Aligned Equilibrium Flow}

\author{M. Sadeghi\inst{1,2}\corrauth{m.sadegh@uok.ac.ir}
       \and M. Goossens\inst{1}\email{marcel.goossens@kuleuven.be}
       }

\institute{Centre for Plasma Astrophysics, K.U. Leuven, Celestijnenlaan 200B, 3001 Heverlee, Belgium
\and Department of Physics, University of Kurdistan, Pasdaran Street, P.O. Box 66177-15175, Sanandaj, Iran}

\abstract
  {Resonant absorption of magnetohydrodynamic (MHD) waves in non-uniform magnetic flux tubes
is a well-established damping and heating mechanism. Its vorticity structure has been
derived only for equilibria with no background flow.}
  {We generalize the vorticity formalism for MHD waves in a cylindrical flux tube to include
a field-aligned equilibrium flow. We investigate whether the field-aligned component of the
curl of the displacement still indicates a loss of Alfv\'enic character, and whether the
Doppler-shifted frequency zero is singular.}
  {We derive analytic expressions for the vorticity, defined as the curl of the velocity
perturbation, and for the curl of the displacement, with arbitrary field and flow profiles,
and the second-order governing equation. We verify the results numerically for
coronal-loop-like equilibria.}
  {For a uniform magnetic field, the field-aligned component of the curl of the displacement
vanishes where the Doppler-shifted frequency vanishes, at a radius depending only on the
wave frequency and flow profile. A second radius, set jointly by the density and flow
gradients, exists for suitable relative layer widths; activation is proved for any smooth
monotonic profile in the limit \(l_v\ll l_\rho\), and the onset threshold is derived for
sine profiles. At both radii the field-aligned vorticity remains non-zero. The
Doppler-shifted zero is a regular point of the governing equation, unlike the critical
layer of classical hydrodynamic shear flow, and exists only for waves whose phase speed is
below the flow speed. We also derive the flow-generalized thin-tube kink dispersion
relation and the thresholds of the negative-energy-wave and Kelvin--Helmholtz instabilities.}
  {In a flow, a vanishing field-aligned component of the curl of the displacement does not
imply a total loss of Alfv\'enic character; diagnostics must use the curl of the velocity
perturbation. The results apply to structures with flow speed comparable to the wave phase
speed, such as spicules and prominence threads.}

\keywords{Magnetohydrodynamics (MHD) -- Sun: corona -- Sun: oscillations
-- Waves -- Instabilities}
\maketitle
\nolinenumbers
\section{Introduction}
\label{sec:intro}

Resonant absorption of magnetohydrodynamic (MHD) waves in non-uniform magnetic flux tubes is
a well-established mechanism for the rapid damping of transverse coronal loop oscillations and
for coronal heating (see the review by \citealt{Goossens2025} and references therein).
The wave changes its properties as it propagates through the non-uniform background.
At the Alfv\'en resonance, where the Doppler-shifted frequency $\Omega(r)$ matches the local
Alfv\'en frequency $\omega_A(r)$, the wave locally becomes almost a classical Alfv\'en wave;
at the cusp resonance, where $\Omega(r)$ matches the local cusp frequency $\omega_C(r)$, it
locally becomes a slow (cusp) mode \citep{Yu2017,Goossens2021}.

In both cases, a thin dissipative layer forms, wave
amplitudes and gradients become large, and energy is efficiently extracted from the global
motion, while the pressure perturbation remains finite
\citep{Sakurai1991,Goossens1992,Goossens2019}.

The vorticity of the wave motion is a central diagnostic of this coupling.
\citet{Goossens2012} first showed that the fundamental kink mode carries a parallel component
of vorticity confined to the non-uniform layer. \citet{Goossens2019,Goossens2020}
extended the analysis to the Alfv\'en continuum, and \citet{Goossens2021} to the cusp continuum.
\citet{Goossens2025} review these studies. In all of them the equilibrium has no
background flow.

Field-aligned flows are ubiquitous in the solar atmosphere. Siphon flows along coronal loops,
upflows in spicules and jets, and mass flows in magnetic pores are observed routinely. Steady flows
have been detected in coronal and transition-region loops \citep{Brekke1997,Winebarger2002}.
In a magnetic pore, \citet{Grant2015} measured a mean upflow of about 8~km\,s$^{-1}$ with peaks near
14~km\,s$^{-1}$. This is comparable to the Alfv\'en speed of about 12~km\,s$^{-1}$ that they estimate
for the pore.
The flow speed is in general a fraction of the local Alfv\'en speed, but can, in specific structures,
approach or exceed it.

A separate line of research has examined how such a flow modifies MHD waves.
\citet{Ryutova1988} was the first to consider negative-energy waves in magnetohydrodynamics, for kink
waves on thin flux tubes in a flow. \citet{Hollweg1990} studied the resonant instability of surface
waves due to velocity shear in an incompressible fluid. The instability occurs below the KH
threshold. \citet{Joarder1997} showed that a magnetosonic mode has negative
energy when the flow speed exceeds its phase speed. Such a mode can become unstable through
dissipative (thermal conduction) or nonlinear mechanisms. \citet{Andries2001} studied
Kelvin--Helmholtz (KH) and resonant flow instabilities for a coronal plume model with plasma
pressure. The threshold flow for the resonant flow instability is significantly smaller than for the
KH instability. For surface waves, \citet{Tirry1998} showed that this
resonant flow instability occurs for velocity shears well below the KH threshold and can be
understood in terms of negative-energy waves, which need a dissipative process to become unstable.
\citet{Soler2011} quantified how a flow modifies the
damping length of propagating kink waves. \citet{Terradas2010} studied the effect of a longitudinal flow on resonantly damped kink
oscillations. They found that, under typical coronal conditions, the effect of the flow on the
damping rate is weak when the density layer is similar to or narrower than the velocity layer
($l_\rho \lesssim l_v$). \citet{Bahari2020} showed that kink waves propagating in the flow direction either damp or
propagate without damping, while waves propagating in the opposite direction can also become
unstable. \citet{Lopin2024} studied transverse oscillations in curved arcade loops (a slab model)
with siphon flow. He found that a sub-Alfv\'enic flow can prohibit resonant absorption of kink
modes when the mode frequencies leave the Alfv\'en continuum. \citet{Sadeghi2021} solved the full flow-modified
connection formula for slow (cusp) resonant absorption of sausage and kink modes under
photospheric magnetic-pore conditions. They found that flow breaks the symmetry between forward-
and backward-propagating waves, and that it can explain the unusually rapid observed damping of
slow surface sausage oscillations in magnetic pores \citep{Grant2015}. These studies have focused on the dispersion relation, the damping rate
and the instability threshold. To our knowledge, they have not considered the vorticity structure of the flowing wave.

The importance of field-aligned flows for MHD wave propagation has been demonstrated in
several recent studies. \citet{Petralia2018} showed with 3D MHD simulations that an aligned
flow maintains its cylindrical symmetry, while a misaligned flow is squashed and fragments;
this confirms that the field-aligned configuration assumed here is physically well defined.
\citet{Skirvin2022} developed a numerical framework for non-uniform equilibria in
cylindrical geometry, using the same governing equations and the same Doppler-shifted
frequency $\Omega(r)=\omega-k_zU_{0z}(r)$. They showed that a non-uniform field-aligned flow
modifies the eigenfunctions and produces vortical motions inside the waveguide; their work
is the closest antecedent to ours, but they do not distinguish the vorticity of the velocity
field from that of the displacement field. \citet{Skirvin2024} showed that a background
rotational flow can increase the Poynting flux of non-axisymmetric modes by more than an
order of magnitude. These studies treat flows as a leading-order ingredient, but focus on the
dispersion relation, eigenfunctions, and energy flux. None addresses the distinction between
$\nabla\times\vect v'$ and $\nabla\times\vect\xi$, which is the subject of this paper.

In a non-uniform plasma with no background flow, \citet{Goossens2019} and \citet{Goossens2025}
show that the parallel vorticity is a spatial diagnostic of Alfv\'enic resemblance. It is
negligible in the uniform interior and exterior and large near the resonant layer. The wave
is magnetosonic-like where the vorticity is weak and Alfv\'en-like where it is strong.

That result concerns an equilibrium with no background flow. To extend this diagnostic to a
flowing equilibrium, we must first examine the quantity that measures the rotational motion
of the wave: the vorticity. Let $\vect\xi(\vect r,t)$ denote the Lagrangian displacement of a
fluid element and $\vect v'(\vect r,t)$ the Eulerian perturbation of the velocity. Perturbations
are Fourier-analyzed as $\propto\exp[i(m\varphi+k_zz-\omega t)]$, where $m$ is the azimuthal
wavenumber, $k_z$ the longitudinal wavenumber, and $\omega$ the angular frequency. The
vorticity of the wave motion is then defined as
\begin{equation}
\vect Z(\vect r,t)\equiv\nabla\times\vect v' .
\label{eq:Zdef}
\end{equation}
For an equilibrium with no background flow, as considered by
\citet{Goossens2012,Goossens2019}, the displacement and the velocity perturbation are related
by
\begin{equation}
\vect v'=-i\omega\,\vect\xi ,
\label{eq:vstatic}
\end{equation}
so that
\begin{equation}
\vect Z=-i\omega\,\nabla\times\vect\xi .
\label{eq:Zstatic}
\end{equation}
This led \citet{Goossens2012,Goossens2019} to use $\nabla\times\vect\xi$ as a quantity that
measures vorticity. For later use we denote this quantity by
\begin{equation}
\vect S(\vect r,t)\equiv\nabla\times\vect\xi .
\label{eq:Sdef}
\end{equation}
However, the relation $\vect v'=-i\omega\,\vect\xi$ does not apply to a stationary equilibrium
in which there is a time-independent stationary flow. The relation between the displacement
$\vect\xi$ and the Eulerian variation of velocity $\vect v'$ is given by Eq.~(9) of
\citet{Goossens1992} for a straight cylindrical plasma with an equilibrium magnetic field
$(B_r,B_\varphi,B_z)=(0,B_\varphi(r),B_z(r))$ and an equilibrium flow
$(v_r,v_\varphi,v_z)=(0,v_\varphi(r),v_z(r))$; the components of this relation are given by
their Eq.~(10). Hence $\nabla\times\vect v'$ differs from $-i\omega\,\nabla\times\vect\xi$
by terms that explicitly contain $(v_\varphi,v_z)$ and radial derivatives of these
quantities. Here we investigate $\nabla\times\vect v'$ and show that
$S_z=(\nabla\times\vect\xi)_z=0$ does not imply total loss of Alfv\'enicity.
We also show that the point $\Omega=0$ exists only for waves whose phase speed does not exceed the
flow speed (Sec.~\ref{sec:regular}).

Observational diagnostics of vorticity fall into two categories. Displacement-based
diagnostics track the apparent motion of intensity features and thereby reconstruct the
Lagrangian displacement $\vect\xi$. Velocity-based diagnostics measure the line-of-sight
velocity directly: Doppler shifts give the first moment of the line profile, and non-thermal
line broadening the second. Both are related to $\vect v'$, only indirectly to $\vect\xi$.
In the no-flow case they are equivalent, since $\vect v'=-i\omega\vect\xi$, and the
vorticity diagnostics of \citet{Goossens2012,Goossens2019} based on $\nabla\times\vect\xi$
are valid.

The distinction is not new to solar MHD. In the no-flow corona,
\citet{VanDoorsselaere2008} showed that coherent kink motion appears as a periodic Doppler
shift, whereas incoherent torsional Alfv\'en motion appears only as non-thermal line
broadening, because blue- and redshifts from different flux surfaces are integrated along the
line of sight; imaging detects the kink boundary motion but misses the Alfv\'en motion
entirely. The same logic applies to a flowing wave. Forward modeling of transverse MHD waves
\citep{Antolin2017} shows that Doppler and line-width signals are computed from the velocity
field, not from the displacement, and that line broadening is tied to the velocity shear
produced by phase mixing and the Kelvin--Helmholtz instability. The quantity most directly
accessible to Doppler and line-width measurements is therefore $\vect Z=\nabla\times\vect v'$,
not $\vect S=\nabla\times\vect\xi$. At a radius where $S_z=0$ but $Z_z\neq0$
(Sec.~\ref{sec:eulerian}), a velocity-based diagnostic would report non-zero vorticity,
while a displacement-based diagnostic would report zero.

\begin{figure}[t]
\centering
\includegraphics[width=\columnwidth]{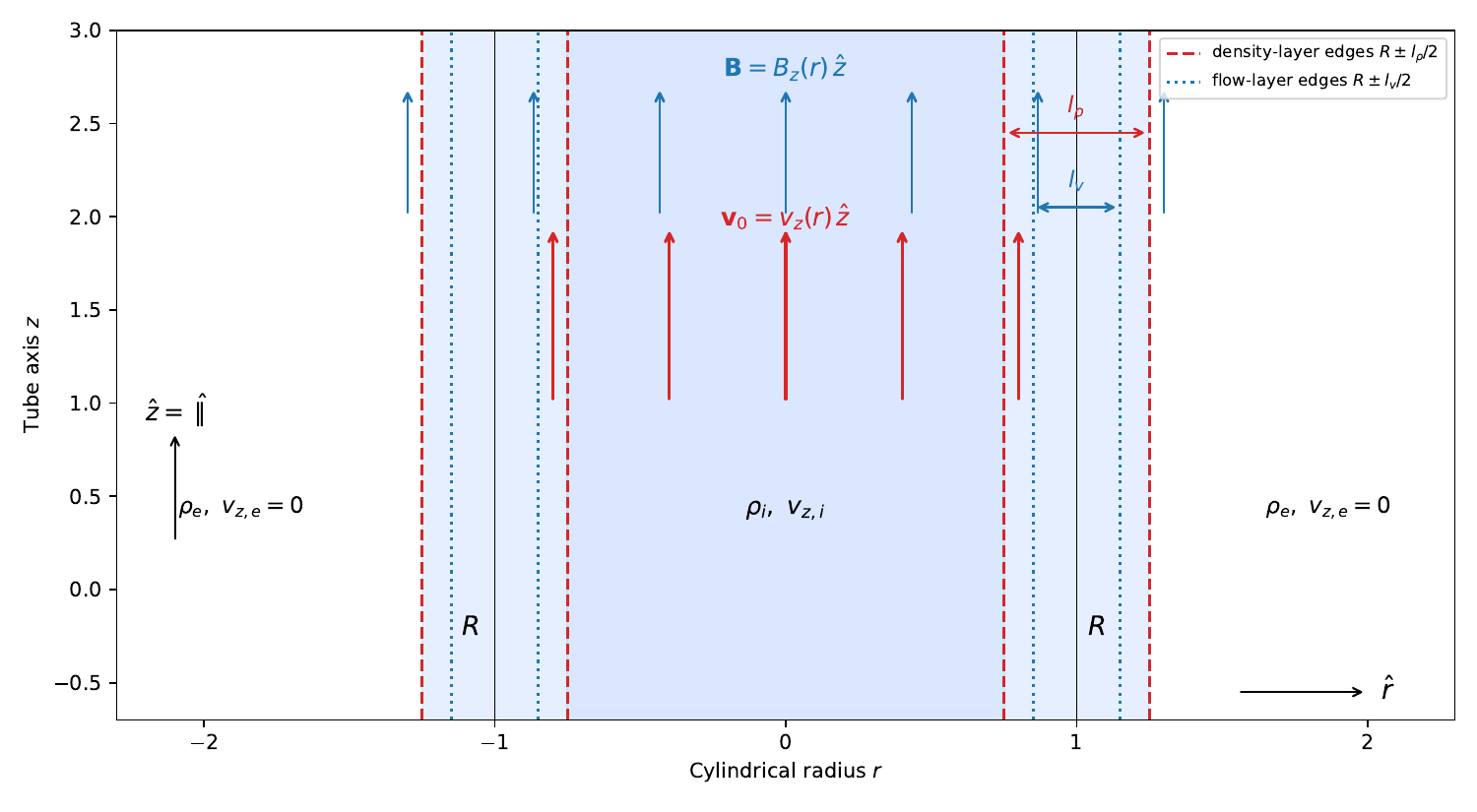}
\caption{Sketch of the equilibrium in a cylindrical cross-section. The flux tube of mean
radius \(R\) has internal density \(\rho_i\) and flow velocity \(v_{z,i}\), and external
values \(\rho_e\), \(v_{z,e}=0\). Density and flow vary across transition layers of widths
\(l_\rho\) and \(l_v\). The magnetic field $B_z(r)\hat{\vect z}$ and the flow
$v_z(r)\hat{\vect z}$ are field-aligned.}
\label{fig:setup}
\end{figure}

Fig.~\ref{fig:setup} shows a sketch of the equilibrium in a cylindrical cross-section. The
flux tube of mean radius \(R\) carries a longitudinal field $B_z(r)\hat{\vect z}$ and a
field-aligned flow $v_z(r)\hat{\vect z}$. Density and flow vary across transition layers
of widths \(l_\rho\) and \(l_v\). The equilibrium is derived in
Sec.~\ref{sec:equilibrium}.

This paper is organized as follows. In Sec.~\ref{sec:equilibrium} we present the equilibrium
and the basic relations. In Sec.~\ref{sec:vorticity} we derive general expressions for all
three components of $\vect Z$ and $\vect S$ with arbitrary field and flow profiles,
extending the no-flow results of \citet{Goossens1992,Goossens2012}. We then show that $Z_z$
does not vanish where $S_z=0$, and that the condition $Q'(r_A)=0$ marks an edge of the Doppler-shifted Alfv\'en continuum. In Sec.~\ref{sec:governing} we re-derive the second-order
governing equation with flow, compare it term by term with \citet{Soler2019}, and prove that
$\Omega=0$ is a regular point rather than a singular critical layer. In
Sec.~\ref{sec:dispersion} we derive the flow-generalized thin-tube kink dispersion relation
and the resulting thresholds for the negative-energy-wave and Kelvin--Helmholtz
instabilities. In Sec.~\ref{sec:criterion} we give a criterion for the existence of a second
radius with $S_z=0$, and in Sec.~\ref{sec:numerics} we verify all analytic results
numerically. We discuss the implications in Sec.~\ref{sec:discussion}.

\section{Basic Relations and Equilibrium}
\label{sec:equilibrium}

We consider a straight cylindrical flux tube of mean radius $R$. The equilibrium is
axisymmetric, with a longitudinal magnetic field and a field-aligned flow:
\begin{equation}
\vect{B}_0 = B_z(r)\,\hat{\vect z}, \qquad
\vect{v}_0 = v_z(r)\,\hat{\vect z}.
\label{eq:B0v0}
\end{equation}
There is no azimuthal component of either the field or the flow, so the flow is exactly
field-aligned. Since $(\vect v_0\cdot\nabla)\vect v_0=0$, this is an equilibrium for any
flow amplitude, provided the total pressure $p_0+B_z^2/(2\mu)$ is constant across the tube.
The total pressure is then uniform, so its Lagrangian and Eulerian perturbations coincide:
$\delta P = P' + \xi_r P_0' = P'$. The equilibrium is fully specified by the density
$\rho_0(r)$, the gas pressure $p_0(r)$, the field $B_z(r)$, and the flow $v_z(r)$.

\subsection{Basic Relations}
\label{sec:basic_relations}

We define the local Alfv\'en speed $v_A(r)$, the local sound speed $v_S(r)$, and the local
Alfv\'en and cusp frequencies $\omega_A(r)$ and $\omega_C(r)$ by
\begin{align}
&v_A^2(r)=\frac{B_z^2(r)}{\mu\rho_0(r)}, \qquad
v_S^2(r)=\frac{\gamma p_0(r)}{\rho_0(r)}, \qquad\nonumber\\
&\omega_A^2(r)=k_z^2v_A^2(r), \qquad
\omega_C^2(r)=\frac{v_S^2(r)}{v_S^2(r)+v_A^2(r)}\,\omega_A^2(r).
\label{eq:speeds}
\end{align}
The field-aligned flow introduces a Doppler shift through the local flow
frequency $\omega_f(r) \equiv k_z v_z(r)$, so that
\begin{equation}
\Omega(r) = \omega - \omega_f(r),
\label{eq:Omega}
\end{equation}
is the frequency measured in the rest frame of the flowing plasma. For brevity we also define
\begin{equation}
Q(r)\equiv\rho_0(r)\big[\Omega^2(r)-\omega_A^2(r)\big].
\label{eq:Qdef}
\end{equation}
Following \citet{Goossens1992} and \citet{Goedbloed2010}, the Lagrangian displacement
components in the field-aligned triad $(\hat{\vect 1}_r,\hat{\vect 1}_\perp,\hat{\vect 1}_\parallel)$
are
\begin{align}
\xi_r &= \frac{1}{Q(r)}\frac{dP'}{dr}, \label{eq:xir}\\
\xi_\perp &= \frac{im/r}{Q(r)}\,P', \label{eq:xiperp}\\
\xi_\parallel &= ik_z\frac{v_S^2(r)}{v_S^2(r)+v_A^2(r)}\frac{1}{\rho_0(r)[\Omega^2(r)-\omega_C^2(r)]}\,P', \label{eq:xipar}
\end{align}
where $P'$ is the Eulerian perturbation of the total pressure. The component
$\xi_\parallel$ has a different denominator, involving the cusp frequency $\omega_C$ rather
than the Alfv\'en frequency $\omega_A$, and is therefore not expressed in terms of $Q$.
Relative to the no-flow formulas, the only change is $\omega\to\Omega(r)$. Each denominator
becomes zero when the Doppler-shifted frequency $\Omega$ matches a local characteristic
frequency. These are the Alfv\'en frequency $\omega_A$ and the cusp frequency $\omega_C$. In
the no-flow case the wave frequency $\omega$ itself takes this role. We ask whether this
substitution rule remains valid under differentiation. Differentiation is needed for the
vorticity and for the governing equation (radial derivatives). The divergence of the
Eulerian velocity perturbation reduces, via Eq.~(3) of \citet{Goossens1992}, to
\begin{equation}
\nabla\cdot\vect{v}' = \frac{i\Omega^3(r)}{\rho_0(r)[v_S^2(r)+v_A^2(r)][\Omega^2(r)-\omega_C^2(r)]}\,P'.
\label{eq:divv}
\end{equation}

\subsection{Equilibrium Profiles}
\label{sec:Equilibrium_Profiles}

The equilibrium is characterized by an internal region ($r<R$), an external region ($r>R$),
and a non-uniform transition layer around \(r=R\) over which the plasma parameters vary
continuously from their internal to their external values. In the following, \(l_\rho\)
denotes the width of the density transition layer and \(l_v\) the width of the flow
transition layer; the two widths are independent. All profiles are smooth, monotonic
functions of \(r\) that go continuously from an internal (subscript~$i$) to an external
(subscript~$e$) value across the corresponding layer. The density profile is a sinusoidal
transition of width \(l_\rho\) centered at \(r=R\):
\begin{equation}
\rho_0(r) =
\begin{cases}
\rho_i, & r \le R - \dfrac{l_\rho}{2}, \\[10pt]
\dfrac{\rho_i + \rho_e}{2} - \dfrac{\rho_i - \rho_e}{2} \sin\!\left(\dfrac{\pi (r - R)}{l_\rho}\right), & R - \dfrac{l_\rho}{2} < r < R + \dfrac{l_\rho}{2}, \\[10pt]
\rho_e, & r \ge R + \dfrac{l_\rho}{2}.
\end{cases}
\label{eq:rho_profile}
\end{equation}
The field-aligned flow velocity has an analogous sinusoidal transition of width \(l_v\):
\begin{equation}
v_z(r) =
\begin{cases}
v_{z,i}, & r \le R - \dfrac{l_v}{2}, \\[10pt]
\dfrac{v_{z,i}}{2} - \dfrac{v_{z,i}}{2} \sin\!\left(\dfrac{\pi (r - R)}{l_v}\right), & R - \dfrac{l_v}{2} < r < R + \dfrac{l_v}{2}, \\[10pt]
0, & r \ge R + \dfrac{l_v}{2}.
\end{cases}
\label{eq:vz_profile}
\end{equation}
The widths \(l_\rho\) and \(l_v\) are independent; density and velocity may vary over
different intervals. In the numerical calculations of Secs.~\ref{sec:criterion}
and~\ref{sec:numerics} we set \(R=1\), \(l_\rho=l_v=0.4R\), \(\rho_e=1\), and \(\rho_i=3\),
unless stated otherwise. This extends earlier studies that assume a single inhomogeneous
layer, for example \citet{Sadeghi2021}, where density, magnetic field, and flow all vary
over the same width. For the numerical calculations we adopt a uniform magnetic field,
\begin{equation}
B_z(r) = B_0 = 1.0 \quad (\text{normalized units, } \mu_0 = 1),
\label{eq:B_profile}
\end{equation}
so that $v_{A,i}=1/\sqrt3$. The analytic derivations of Sec.~\ref{sec:vorticity} are fully
general and allow arbitrary $B_z(r)$.

\begin{figure}[t]
\centering
\includegraphics[width=\columnwidth]{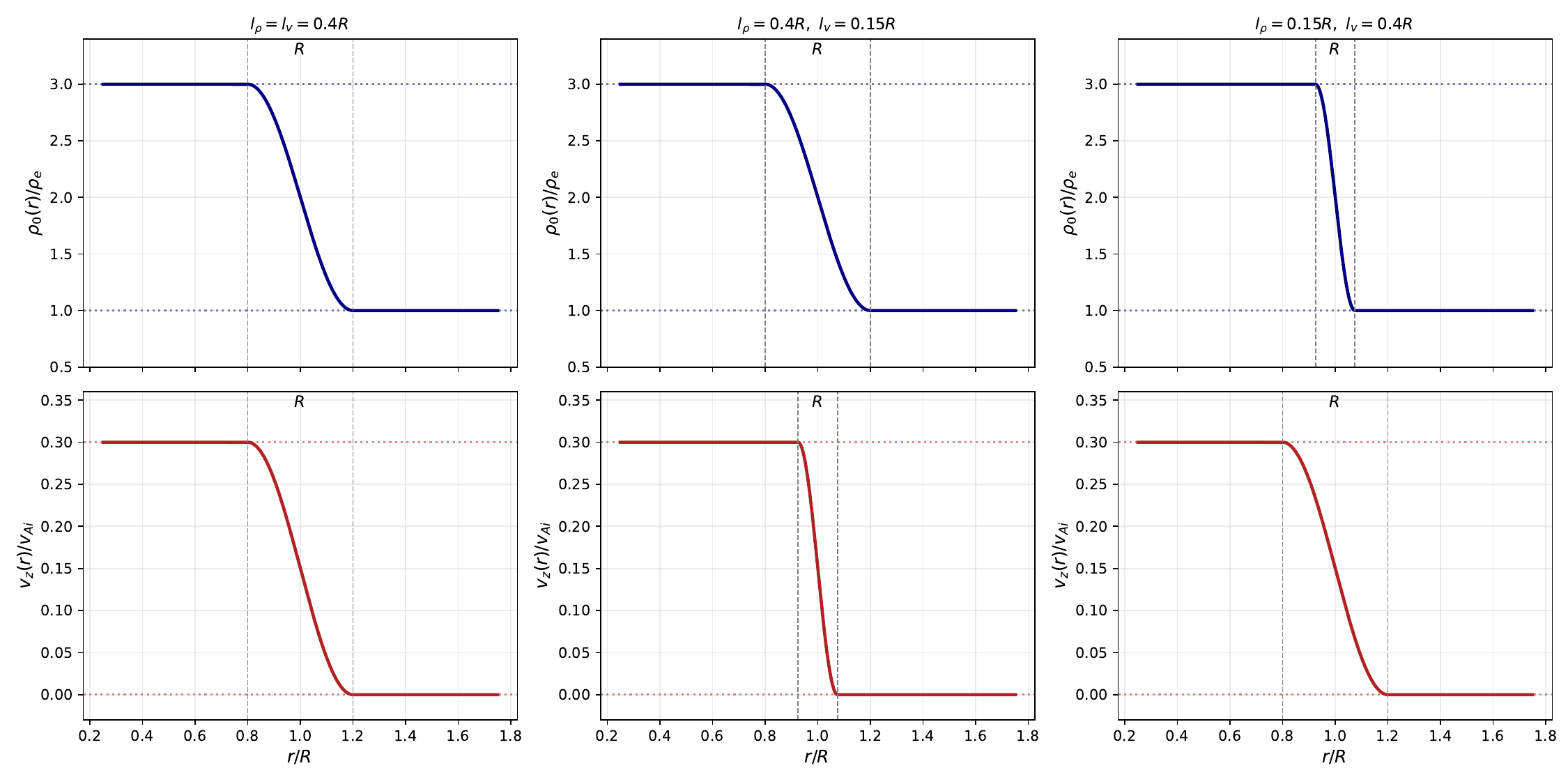}
\caption{Equilibrium profiles of Eqs.~\eqref{eq:rho_profile} and~\eqref{eq:vz_profile}
for $\rho_i/\rho_e=3$ and $v_{z,i}/v_{A,i}=0.3$. Top: density $\rho_0/\rho_e$.
Bottom: flow $v_z/v_{A,i}$. Columns: $l_\rho=l_v=0.4R$; $l_v=0.15R$; $l_\rho=0.15R$.
Dashed lines: layer edges; solid line: $R$.}
\label{fig:profiles}
\end{figure}

The profiles are continuous and continuously differentiable at the layer edges, so no
special treatment is required in the numerical integration. They are shown in
Fig.~\ref{fig:profiles}.

\section{Vorticity Components with Flow}
\label{sec:vorticity}

\subsection{Derivation of the Field-Aligned Component $S_z$}
\label{sec:vorticity_deriv}

We derive $S_z=(\nabla\times\vect\xi)_z$ from Eqs.~(\ref{eq:xir})--(\ref{eq:xiperp}). For
perturbations $\propto\exp[i(m\varphi+k_zz-\omega t)]$, the $z$-component of the curl in
cylindrical coordinates gives
\begin{equation}
S_z = \frac{d\xi_\perp}{dr}+\frac{\xi_\perp}{r}-\frac{im}{r}\xi_r.
\label{eq:curl_cyl}
\end{equation}
Substituting Eqs.~(\ref{eq:xir}) and (\ref{eq:xiperp}) into
Eq.~(\ref{eq:curl_cyl}) and differentiating $\xi_\perp$ by the quotient rule,
\begin{equation}
S_z = im\left[\frac{1}{rQ}\frac{dP'}{dr}-\frac{P'}{r^2Q}-\frac{P' Q'}{rQ^2}\right]
+\frac{im}{r^2}\frac{P'}{Q}-\frac{im}{r}\frac{1}{Q}\frac{dP'}{dr}.
\end{equation}
The first and last terms cancel, as do the second and fourth. Only the term containing
$Q'\equiv dQ/dr$ remains:
\begin{equation}
S_z = -i\frac{m}{r}\,\frac{Q'(r)}{Q(r)^2}\,P'.
\label{eq:curlpar_const}
\end{equation}
Because $\xi_r$ and $\xi_\perp$ share the same denominator $Q$, all terms in
Eq.~(\ref{eq:curl_cyl}) that do not contain $Q'$ cancel identically, so that
$S_z$ remains proportional to $Q'(r)\,P'/Q^2$. Consequently, apart from the zeros of
$P'$, the zeros of $S_z$ coincide with the zeros of $Q'(r)$. Equation~(\ref{eq:curlpar_const})
therefore has the same form as the no-flow result of \citet{Goossens2019}. The flow enters
only through $\Omega$ in $Q$, so the equation holds unchanged in the presence of flow.
The flow-shear terms specific to a stationary plasma appear only when we go from
$\vect S$ to $\vect Z$ (Sec.~\ref{sec:eulerian}).

The derivative $Q'$ follows directly from the definition of $Q$ in Eq.~\eqref{eq:Qdef}:
\begin{equation}
Q'(r) = \big(\rho_0\Omega^2\big)' - \big(\rho_0\omega_A^2\big)'
    = \rho_0'\Omega^2 + 2\rho_0\Omega\,\Omega' - \big(\rho_0\omega_A^2\big)'.
\label{eq:Qprime_step1}
\end{equation}
Since $\Omega(r)=\omega-k_zv_z(r)$ with $\omega$ constant, $\Omega'=-k_zv_z'$. The
Alfv\'en frequency satisfies $\omega_A^2=k_z^2B_z^2/(\mu\rho_0)$, so that
$\omega_A^2\propto B_z^2/\rho_0$. Only when $B_z$ is uniform is $\omega_A^2$
proportional to $\rho_0^{-1}$ alone. Correspondingly, the product
$\rho_0\omega_A^2=k_z^2B_z^2/\mu$ is constant only when $B_z$ is uniform; for
radially structured $B_z$ its derivative does not vanish. For a radially structured field,
\begin{equation}
\big(\rho_0\omega_A^2\big)' = \frac{2k_z^2B_zB_z'}{\mu}
= 2\rho_0\omega_A^2\,L_{B_z},
\label{eq:rhoomegaA_prime}
\end{equation}
where $L_X\equiv X^{-1}dX/dr$. For uniform $B_z$, $L_{B_z}=0$ and the last term in
Eq.~\eqref{eq:Qprime_step1} vanishes, as expected. Collecting terms in
Eq.~\eqref{eq:Qprime_step1},
\begin{equation}
Q'(r) = \rho_0'(r)\,\Omega^2(r) - 2\rho_0(r)\,\Omega(r)\,k_zv_z'(r) - 2\rho_0(r)\,\omega_A^2(r)\,L_{B_z}(r).
\label{eq:Qprime14}
\end{equation}
Writing $\rho_0'=\rho_0 L_{\rho_0}$ and $k_zv_z'=\omega_f L_{v_z}$ we obtain
\begin{equation}
Q'(r) = \rho_0(r)\Big[\Omega^2(r) L_{\rho_0}(r) - 2\Omega(r)\,\omega_f(r)\,L_{v_z}(r) - 2\omega_A^2(r) L_{B_z}(r)\Big].
\label{eq:Fprime}
\end{equation}
Dividing Eq.~(\ref{eq:Fprime}) by $\rho_0\Omega^2$ and setting the result to zero gives, for
$\Omega\neq0$, the condition for $S_z=0$,
\begin{equation}
L_{\rho_0} = \frac{2\omega_f}{\Omega}L_{v_z} + \frac{2\omega_A^2}{\Omega^2}L_{B_z}.
\label{eq:vanish_general}
\end{equation}
For $L_{B_z}=0$ (constant field), Eq.~(\ref{eq:vanish_general}) reads
$L_{\rho_0}=2(\omega_f/\Omega)L_{v_z}$. For constant $B_z$, Eq.~(\ref{eq:Fprime}) shows that
$Q'=\rho_0\Omega\,[\Omega L_{\rho_0}-2\omega_fL_{v_z}]$ has the factor $\Omega$. Then $S_z$ also vanishes at the radius where $\Omega=0$. We denote this
radius by $r_c$. This zero is not contained in Eq.~(\ref{eq:vanish_general})
because of the division by $\Omega$. This zero depends on $\omega$ and $v_z(r)$ only, and not on the density
(Sec.~\ref{sec:criterion}). For non-uniform $B_z$, $Q'(r_c)=-2\rho_0\omega_A^2L_{B_z}\neq0$, and $\Omega=0$ is not a zero of $S_z$. The term in
$L_{v_z}$ is a direct consequence of the background flow and does not appear in no-flow
studies. The no-flow case is the limit $v_z\to0$: then $S_z=0$ requires $L_{\rho_0}=0$ for
uniform $B_z$, and $L_{\rho_0}=2(\omega_A^2/\omega^2)L_{B_z}$ for non-uniform $B_z$. The
term in $L_{B_z}$ is therefore present in the no-flow case too. It is not caused by the
flow. The flow supplies the $L_{v_z}$ term. Eq.~(\ref{eq:vanish_general}) is purely
algebraic. Together with the zero at \(\Omega=0\), it identifies the radii
at which \(S_z=0\), but by itself it does not determine whether these radii
are physically special. Specifically, it does not tell us (i) whether
they coincide with a resonance of the governing equation, (ii) whether the
governing equation is singular there, or (iii) whether the vorticity
of the velocity field vanishes there. These three questions are addressed in
Secs.~\ref{sec:eulerian}--\ref{sec:regular}.

\subsection{Vorticity in a Stationary Plasma}
\label{sec:eulerian}

With $\vect Z=\nabla\times\vect v'$ and $\vect S=\nabla\times\vect\xi$, in a plasma with
no background flow $\vect v'=-i\omega\vect\xi$ and $\vect Z=-i\omega\vect S$. In a
stationary plasma this proportionality no longer holds, and the two quantities must be
carefully distinguished. Eq.~(\ref{eq:vanish_general}) and the zero at $\Omega=0$ identify where $S_z=0$. By itself
it cannot tell whether this zero corresponds to a real change in the rotational motion of
the fluid or only to the way we describe the motion. The physically fundamental quantity
is $\vect Z$, since it is $\vect v'$, not $\vect\xi$, that enters the momentum of the fluid
and that a velocity-sensitive observable would probe.

We use the kinematic relation of Eq.~(9) of \citet{Goossens1992}, which is a special case
of the general expression $\vect v' = D\vect\xi/Dt - (\vect\xi\cdot\nabla)\vect v_0$,
where $D/Dt=\partial/\partial t + \vect v_0\cdot\nabla$ is the material derivative. For
perturbations of the form $\propto\exp[i(m\varphi+k_zz-\omega t)]$, the time derivative
gives $-i\omega$ and the advective term gives $ik_zv_z(r)$, so that
$D/Dt\to-i[\omega-k_zv_z(r)]\equiv-i\Omega(r)$, with $\Omega(r)$ the Doppler-shifted
frequency defined in Eq.~\eqref{eq:Omega}. Thus
\begin{equation}
\vect v' = -i\Omega(r)\,\vect\xi - \xi_r\frac{dv_z}{dr}\hat{\vect z} .
\label{eq:vprime}
\end{equation}
We take the curl of Eq.~(\ref{eq:vprime}) in cylindrical coordinates $(r,\varphi,z)$. The
displacement $\vect\xi$ in Eqs.~(\ref{eq:xir})--(\ref{eq:xipar}) is expressed in the
field-aligned triad $(\hat{\vect 1}_r,\hat{\vect 1}_\perp,\hat{\vect 1}_\parallel)$, but
for the equilibrium considered here ($B_\varphi=0$, $v_\varphi=0$) this triad coincides
with the cylindrical one: $\hat{\vect 1}_r=\hat{\vect r}$,
$\hat{\vect 1}_\perp=\hat{\vect\varphi}$, $\hat{\vect 1}_\parallel=\hat{\vect z}$. The
components satisfy $\xi_\perp=\xi_\varphi$ and $\xi_\parallel=\xi_z$, and the three
components of the curl in cylindrical coordinates are
\begin{align}
Z_z &= -i\Omega(r)\,S_z + ik_z\frac{dv_z}{dr}\,\xi_\perp, \label{eq:curlv_par}\\
Z_\varphi &= -i\Omega(r)\,S_\varphi - ik_z\frac{dv_z}{dr}\,\xi_\parallel
             + \frac{d}{dr}\!\left(\xi_r\frac{dv_z}{dr}\right), \\
Z_r &= -i\Omega(r)\,S_r - i\frac{m}{r}\frac{dv_z}{dr}\,\xi_r. \label{eq:curlv_r}
\end{align}
In the no-flow limit $v_z\to0$, all explicit flow-derivative terms vanish and
$\vect Z=-i\omega\vect S$, as required.

At a radius where $S_z=0$ [Eq.~(\ref{eq:vanish_general}) or $\Omega=0$], Eq.~(\ref{eq:curlv_par}) gives
\begin{equation}
Z_z = ik_z\frac{dv_z}{dr}\,\xi_\perp
\label{eq:eulerian_nonzero}
\end{equation}
in general. Its magnitude follows from Eq.~(\ref{eq:eulerian_nonzero}),
\begin{equation}
|Z_z| = |k_z v_z' \xi_\perp| = \left|\frac{m\,k_z\,v_z'\,P'}{r\,Q}\right|,
\label{eq:Zz_magnitude}
\end{equation}
and is controlled by the local flow shear $v_z'$ and by the displacement amplitude
$\xi_\perp \propto P'/Q$. In the limit of weak flow shear ($v_z'\to0$), Eq.~(\ref{eq:curlv_par}) gives \(Z_z=-i\Omega S_z\), so that \(S_z=0\) still implies \(Z_z=0\). The no-flow relation \(Z_z=-i\omega S_z\) is recovered only when \(v_z\to0\) as well. The
magnitude of $Z_z$ at $S_z=0$ therefore measures how far the flowing equilibrium departs
from the no-flow case. It is not a small residual: Table~\ref{tab:zz_ratio} lists
$|Z_z(r_c)|/\max_r|Z_z|$ for representative values of $\omega/(k_z v_{z,i})$. For the fiducial case of Sec.~\ref{sec:numerics}
(\(\rho_i/\rho_e=3\), \(v_{z,i}=0.3\,v_{A,i}\), \(\omega_1=0.09\)) the ratio is
\(\approx0.96\); at fixed $\omega/(k_zv_{z,i})$ it is nearly independent
of the flow amplitude (column variations $<1\%$) and reaches its maximum of unity on the outer
side of the layer ($r_c\simeq1.026\,R$), decreasing to $\approx0.40$ near the inner edge
($r_c\simeq0.882\,R$). The ratio is independent of the normalization of the solution, since both $|Z_z(r_c)|$ and $\max|Z_z|$ scale with it, and it depends only weakly on $v_{z,i}$ for the sub-Alfv\'enic flows considered. It does depend on the integration constants of the second-order equation (Sec.~\ref{sec:numerics}); all entries of Table~\ref{tab:zz_ratio} are computed for the same initial condition.
At the radius $r_c$ where $\Omega=0$, the term $-i\Omega S_z$ vanishes whatever the value
of $S_z$, and $Z_z$ is carried entirely by the flow-shear term. We define this radius
formally by
\begin{equation}
\Omega(r_c)=0
\quad\Longleftrightarrow\quad
\omega=k_zv_z(r_c).
\label{eq:rc_def}
\end{equation}
Such a radius exists only when the wave phase speed $\omega/k_z$ lies in the range of the
flow speed $v_z(r)$, as discussed in Sec.~\ref{sec:regular}. With
$\xi_\perp=(im/r)P'/Q$ and $Q(r_c)=-\rho_0\omega_A^2$,
\begin{equation}
Z_z(r_c)=\frac{m\,k_zv_z'}{r\,\rho_0\,\omega_A^2}\,P'\Big|_{r_c}.
\end{equation}

\begin{table}[t]
\centering
\caption{
Normalized residual vorticity \(|Z_z(r_c)|/\max_r|Z_z|\) at \(r_c\), versus \(\omega/(k_z v_{z,i})\), for three flow amplitudes. Same solution as in Sec.~\ref{sec:numerics}.
}
\label{tab:zz_ratio}
\begin{tabular}{c c c c c c}
\hline\hline
\(\omega/(k_z v_{z,i})\) & \(r_c/R\) & side
  & \multicolumn{3}{c}{\(|Z_z(r_c)|/\max_r|Z_z|\)} \\
\cline{4-6}
  & & & \(v_{z,i}=0.2\,v_{A,i}\) & \(0.3\,v_{A,i}\) & \(0.4\,v_{A,i}\) \\
\hline
0.10 & 1.118 & outer & 0.703 & 0.700 & 0.696 \\
0.30 & 1.052 & outer & 0.979 & 0.979 & 0.980 \\
0.40 & 1.026 & outer & 1.000 & 1.000 & 0.999 \\
0.50 & 1.000 & center& 0.971 & 0.969 & 0.966 \\
0.70 & 0.948 & inner & 0.784 & 0.777 & 0.768 \\
0.90 & 0.882 & inner & 0.413 & 0.405 & 0.395 \\
\hline\hline
\end{tabular}
\end{table}

Inserting $S_z$ from Eq.~(\ref{eq:curlpar_const}) and $\xi_\perp=(im/r)P'/Q$ into
Eq.~(\ref{eq:curlv_par}) gives $Z_z$ in closed form,
\begin{equation}
Z_z = -\frac{m}{r}\,\frac{P'}{Q^2(r)}\Big[\Omega(r)\,Q'(r)+k_zv_z'(r)\,Q(r)\Big].
\label{eq:Zz_closed}
\end{equation}
For constant $B_z$ the bracket equals $\rho_0'\Omega^3-\rho_0k_zv_z'(\Omega^2+\omega_A^2)$.
Like $S_z$, $Z_z$ is proportional to $P'$. At a zero of $P'$ both $S_z$ and $Z_z$
vanish, because $\xi_\perp\propto P'$. The statement that $S_z=0$ does not imply
$Z_z=0$ therefore concerns the zeros of $Q'$. At such a zero with $\Omega\neq0$,
Eq.~(\ref{eq:Zz_closed}) reduces to $Z_z=-(m/r)\,k_zv_z'P'/Q\neq0$.
Eq.~(\ref{eq:Zz_closed}) also shows that $Z_z$ has its own zeros, at other radii than
$S_z$.

It is instructive to compare the divergences of the two fields. For the divergence the
product-rule and explicit flow-shear contributions are equal and opposite:
$\nabla\cdot(\Omega\vect\xi)$ contributes $+ik_zv_z'\xi_r$ through
$\nabla\Omega\cdot\vect\xi$, while
$\nabla\cdot[-\xi_r(dv_z/dr)\hat{\vect1}_z]=-ik_zv_z'\xi_r$. This leaves
$\nabla\cdot\vect v' = -i\Omega\,\nabla\cdot\vect\xi$, used in Sec.~\ref{sec:governing},
with no residual flow-shear term. For the curl the two contributions do not cancel, which
gives the extra terms of Eqs.~(\ref{eq:curlv_par})--(\ref{eq:curlv_r}). Consequently both
divergences vanish together at $r_c$: Eq.~(\ref{eq:divxi_target}) gives
$\nabla\cdot\vect\xi(r_c)=0$ since $\Omega^2\to0$, and hence
$\nabla\cdot\vect v'(r_c)=-i\Omega(r_c)\nabla\cdot\vect\xi(r_c)=0$.

Hence $S_z=0$ does not imply a loss of Alfv\'enicity in the velocity field. At
$S_z=0$ the field-aligned vorticity $Z_z$ is non-zero
(Eq.~\ref{eq:eulerian_nonzero}). This is the central physical result of this paper.

\subsection{Connection to Flow Instabilities}
\label{sec:instability}

Eq.~(\ref{eq:eulerian_nonzero}) settles the kinematic question and raises a dynamical one.
The radius where $S_z=0$ is not itself a special location for the fluid motion. Is it
nevertheless correlated with a special radius of the flowing equilibrium? The obvious
candidate is the onset of flow-driven instability, since both are controlled by the
competition between flow shear and restoring (density or magnetic) gradients.

To examine this connection, we consider two known flow-driven instability thresholds
for MHD waves in a flowing flux tube: the resonant threshold $U_c$ for the appearance
of a negative-energy wave, which can drive the resonant flow instability (RFI) in a
dissipative plasma \citep{Andries2001}, and the classical Kelvin--Helmholtz (KH)
instability. The threshold $U_c$ lies below the KH threshold $U_{KH}$. Both follow
from a dispersion relation quadratic in $\omega$, $a\omega^2+b\omega+c=0$
\citep[e.g.,][]{Ruderman1995}: the condition $c=0$ marks the appearance of the
negative-energy wave, while $b^2-4ac=0$ marks the KH threshold. The resonant
instability itself requires, in addition, a dissipative coupling to the continuum
\citep{Andries2001}.

At the Alfv\'en resonance, where \(Q=0\), $S_z\propto Q'/Q^2$ is not defined by
Eq.~(\ref{eq:curlpar_const}) alone. We denote by $r_A$ the radius at which $Q(r_A)=0$, that
is, where the Doppler-shifted frequency matches the local Alfv\'en frequency,
$\Omega^2(r_A)=\omega_A^2(r_A)$. This is to be distinguished from the radius $r_c$
defined in Eq.~\eqref{eq:rc_def}. The algebraic condition at $r_A$ is $Q'(r_A)=0$. This
is the same condition as $S_z=0$ away from the resonance, but at the resonance it has a
different meaning: it makes $Q$ vanish to second order, so the resonance becomes
degenerate and requires a separate treatment. The jump of \(\xi_r\) across a simple resonance is inversely proportional to \(|Q'(r_A)|\) \citep{Goossens1992,Tirry1998}. This formula fails as \(Q'(r_A)\to0\). For \(Q'(r_A)=0\) and \(Q''(r_A)\neq0\), \(Q\) has a double zero, and for \(m\neq0\) the logarithmic singularity of \(\xi_r\) is replaced by a simple pole, \(\xi_r\propto(r-r_A)^{-1}\). The resonance then lies at an edge of the Doppler-shifted Alfv\'en continuum, and the standard jump condition no longer applies. Just beyond the edge, the mode frequency leaves the continuum and resonant damping stops \citep{Tirry1998}. This is related to the result of \citet{Bahari2020} that kink waves can propagate without damping for particular values of the flow speed. When we evaluate condition (\ref{eq:vanish_general}) for
constant $B_z$ at the Alfv\'en resonance point ($\Omega=\pm\omega_A$), we find
$\Omega/\omega_f = \pm 1/M_A$, with $M_A\equiv v_z/v_A$ the Alfv\'enic Mach number, so that
\begin{equation}
L_{v_z}\big|_{r_A} = \pm\frac{1}{2M_A}\,L_{\rho_0}\big|_{r_A}.
\label{eq:MA_relation}
\end{equation}
The Alfv\'enic Mach number, which also appears in the instability thresholds, thus enters
the condition for an edge of the continuum. Note that $M_A$ in Eq.~(\ref{eq:MA_relation}) is evaluated at
$r_A$, whereas the thresholds $U_c$ and $U_{KH}$ of Sec.~\ref{sec:dispersion} are defined
with the internal flow speed. The two are therefore related but not identical.

\section{The Governing Equation and the Point $\Omega=0$}
\label{sec:governing}

\subsection{Derivation}

We now ask whether the governing equation for the radial structure of the wave becomes
singular at $r=r_c$, where $\Omega(r_c)=0$ [Eq.~\eqref{eq:rc_def}], as the classical
Rayleigh equation for hydrodynamic shear flow does at its critical layer. The second-order
equation for $\xi_r$ (equivalently $P'$) is given by \citet{Goossens1992}; we re-derive it
here to exhibit the role of the Doppler-shifted frequency \(\Omega(r)\) in each coefficient.

Eq.~(\ref{eq:xir}) rearranges to (see Eq.~12 of \citealt{Goossens1992})
\begin{equation}
\frac{dP'}{dr} = Q(r)\,\xi_r.
\label{eq:dpdr}
\end{equation}
A second relation follows from equating two expressions for $\nabla\cdot\vect v'$. Because
$\nabla\cdot\vect v_0=0$ for this equilibrium, the kinematic relation
Eq.~(\ref{eq:vprime}) gives $\nabla\cdot\vect v' = -i\Omega(r)\,\nabla\cdot\vect\xi$. All
flow-shear correction terms cancel, as shown in Sec.~\ref{sec:eulerian}. Equating this to
Eq.~(\ref{eq:divv}) and solving for $\nabla\cdot\vect\xi$,
\begin{equation}
\nabla\cdot\vect\xi = -\frac{\Omega^2(r)}{\rho_0(r)[v_S^2(r)+v_A^2(r)][\Omega^2(r)-\omega_C^2(r)]}\,P'.
\label{eq:divxi_target}
\end{equation}
We now compute $\nabla\cdot\vect\xi$ directly from
Eqs.~(\ref{eq:xir})--(\ref{eq:xipar}). In cylindrical coordinates, with
$\xi_\varphi=\xi_\perp$ and $\xi_z=\xi_\parallel$, the divergence is
$\nabla\cdot\vect\xi = r^{-1}d(r\xi_r)/dr + (im/r)\xi_\varphi + ik_z\xi_z$. Substituting
Eqs.~(\ref{eq:xiperp}) and (\ref{eq:xipar}) for the algebraic terms,
\begin{equation}
\begin{split}
\nabla\cdot\vect\xi = {} & \frac1r\frac{d(r\xi_r)}{dr} \\
& - \left[\frac{m^2/r^2}{\rho_0(r)[\Omega^2(r)-\omega_A^2(r)]}
+ \frac{k_z^2v_S^2(r)/[v_S^2(r)+v_A^2(r)]}{\rho_0(r)[\Omega^2(r)-\omega_C^2(r)]}\right]P'.
\end{split}
\label{eq:divxi_direct}
\end{equation}
Equating Eqs.~(\ref{eq:divxi_target}) and (\ref{eq:divxi_direct}) and eliminating
$\omega_A^2$ and $\omega_C^2$ in favor of $v_A^2$, $v_S^2$, $k_z^2$ gives, after a lengthy
but elementary simplification that we verified by direct symbolic computation,
\begin{equation}
\frac{1}{r}\frac{d(r\xi_r)}{dr} = -\frac{\mathcal C(r)}{\mathcal D(r)}\,P',
\label{eq:divB}
\end{equation}
where
\begin{equation}
\mathcal D(r) = Q(r)\,\big[\Omega^2(r)-\omega_C^2(r)\big]\,\big[v_S^2(r)+v_A^2(r)\big],
\label{eq:D}
\end{equation}
\begin{equation}
\mathcal C(r) = \Omega^4(r) - [v_S^2(r)+v_A^2(r)][\Omega^2(r)-\omega_C^2(r)]\left(\frac{m^2}{r^2}+k_z^2\right),
\label{eq:C}
\end{equation}
and $Q(r)$ is defined in Eq.~\eqref{eq:Qdef}. Eliminating $\xi_r$ between
Eqs.~\eqref{eq:dpdr} and~\eqref{eq:divB} gives the master equation
\begin{equation}
\frac{d}{dr}\left[\frac{\mathcal D(r)}{r\mathcal C(r)}\frac{d(r\xi_r)}{dr}\right]
+ Q(r)\,\xi_r = 0
\label{eq:master}
\end{equation}
This equation can be found in \citet{Goossens1992} (their Eq.~16).

\subsection{Validation against independent derivations}
\label{sec:validation}

To verify the derivation, we subject Eq.~(\ref{eq:master}) to three independent checks.

As $v_z\to0$, Eq.~(\ref{eq:master}) reduces exactly to the classical Hain--L\"ust-type
equation of \citet{Sakurai1991} and \citet{Goossens1992}. \citet{Sadeghi2021} obtain the
same pair of coupled first-order equations for a flowing flux tube; their $\mathcal D$ and
$C_2$ match our $\mathcal D$ and $\mathcal C$ term for term.

\citet{Soler2019} states that his governing
equation for $P'$ in a flowing, pressureless ($\beta=0$) flux tube is obtained from Eq.~(18) of
\citet{Goossens1992}. In his notation, where $Q(r)=\rho_0(r)[\Omega^2(r)-k_z^2v_A^2(r)]$ is the
same quantity defined in Eq.~\eqref{eq:Qdef},
\begin{equation}
\frac{d^2P'}{dr^2}+\left[\frac1r-\frac{Q'(r)}{Q(r)}\right]\frac{dP'}{dr}
+\left(\frac{Q(r)}{B_z^2/\mu}-\frac{m^2}{r^2}\right)P'=0.
\label{eq:soler_eq9}
\end{equation}
Eq.~(\ref{eq:soler_eq9}) is a special case of Eq.~(18) of \citet{Goossens1992}. Eliminating
$\xi_r$ between our Eqs.~(\ref{eq:dpdr}) and (\ref{eq:divB}) in the pressureless limit
($v_S^2\to0$, so $\omega_C\to0$) gives a second-order equation for $P'$ alone. We verified
by direct symbolic computation that this equation is identical, coefficient by coefficient
and with zero residual, to Eq.~(\ref{eq:soler_eq9}).

\citet{Soler2019} gives the coefficient \(f_1\) that appears in the logarithmic singularity of \(\xi_r\) at the resonance as \(|f_1| = \big|\Omega^2\rho_0' - 2k_z\Omega\rho_0v_z'\big|_{r=R}\). This is, term for term, exactly our \(Q'(R)\) from Eq.~(\ref{eq:Fprime}) (constant-\(B_z\) case) evaluated at \(r=R\). The jump of \(\xi_r\) across the resonance is inversely proportional to \(|f_1|\). When \(f_1=0\), this standard resonance expansion breaks down. For \(m\neq0\), the logarithmic singularity is replaced by a simple pole, and the resonance marks an edge of the Doppler-shifted Alfv\'en continuum (Sec.~\ref{sec:instability}).

\subsection{Regularity of the Point $\Omega = 0$}
\label{sec:regular}

Eq.~(\ref{eq:master}) has the no-flow form with $\omega\to\Omega(r)$ throughout, including
inside the derivative operator. It has no additional term of the kind found in the Rayleigh
equation for hydrodynamic shear flow, where a term $\propto d^2U/dr^2$ appears at the
critical layer. That $\Omega=0$ is a regular point is already evident from
\citet{Goossens1992}. We show it directly. At the radius $r=r_c$ defined in
Eq.~\eqref{eq:rc_def},
\begin{equation}
\mathcal D(r_c) = \rho_0(r_c)\,\omega_A^2(r_c)\,\omega_C^2(r_c)\,[v_S^2(r_c)+v_A^2(r_c)],
\end{equation}
\begin{equation}
\mathcal C(r_c) = [v_S^2(r_c)+v_A^2(r_c)]\,\omega_C^2(r_c)\left(\frac{m^2}{r_c^2}+k_z^2\right),
\end{equation}
are both finite and generically non-zero. In the pressureless limit $\omega_C\to0$ both are
proportional to $\omega_C^2$, but the ratio $\mathcal D/\mathcal C$ that enters
Eq.~(\ref{eq:master}) stays finite. The point $\Omega=0$ is therefore a regular point of
the governing MHD wave equation. In hydrodynamics the corresponding critical layer is
singular. The only singularities of the MHD system (in the formulation for $P'$) are the
Doppler-shifted Alfv\'en and cusp resonances at $\Omega=\pm\omega_A$ and $\Omega=\pm\omega_C$.
In the equation for $\xi_r$ the zeros of $\mathcal C$ are apparent singularities. In MHD
there is therefore no separate flow critical layer: it is absorbed in the shifted Alfv\'en
and slow (cusp) resonances.

The point $r_c$ exists only if the phase speed $\omega/k_z$ lies in the range of $v_z(r)$.
Generically, for phase speeds strictly below the internal flow speed ($0<\omega<k_zv_{z,i}$),
the radius \(r_c\) is a well-defined point inside the transition layer. At the marginal case
\(\omega=k_zv_{z,i}\), $\Omega=0$ over the entire uniform interior, and \(r_c\) coincides with
the inner edge of the layer. A mode whose phase speed is below the flow speed is a
negative-energy wave \citep{Joarder1997}. For surface waves, \citet{Tirry1998} found that
the critical flow speed at which the mode becomes a negative-energy wave is given by
$k_zV=\omega_r$, which is the condition $\Omega=0$. The resonant flow instability occurs in
this regime, where $\Omega<0$. For a sub-Alfv\'enic flow this is far below the Alfv\'en
continuum, where $\omega_A\ge k_zv_{A,\min}$. For the fiducial parameters of
Sec.~\ref{sec:numerics} the range is $\omega\lesssim0.17$, whereas the kink frequency is
about $0.7$. Resonantly damped Alfv\'enic kink waves in coronal loops with $v_z\ll v_A$
therefore have no point $\Omega=0$. The point $r_c$ and the mechanism $\Omega=0$ for $S_z=0$
matter for waves with phase speeds comparable to the flow speed, for instance in spicules
and prominence threads, or for flows close to the thresholds of Sec.~\ref{sec:dispersion}.

\subsection{Thin-Tube Dispersion Relation and Instability Thresholds}
\label{sec:dispersion}

Section~\ref{sec:instability} showed that the Alfv\'enic Mach number, which also controls flow
instability, enters the condition $Q'(r_A)=0$. That argument used only
local conditions at $r_A$ and did not give a dispersion relation for the tube as a whole.
We now derive it explicitly. This makes the $U_c$ and $U_{KH}$ thresholds quantitative.

In the thin-tube limit ($k_zR\ll1$, well satisfied for typical coronal loops, where
$k_zR\sim0.1$--$0.2$ for the fundamental mode) the power-law forms used here follow from the
small-argument limit of the exact Bessel solutions of Sec.~\ref{sec:governing}. For
$|\kappa r|\ll1$, $J_m(\kappa r)$ and $I_m(\kappa r)$ behave as $\propto(\kappa r)^m$ and
$K_m(\kappa r)\propto(\kappa r)^{-m}$. The regular interior and decaying exterior solutions
reduce to $P'=Ar^m$ ($r<R$) and $P'=A'r^{-m}$ ($r>R$), with internal flow $v_{z,i}$ and
external flow $v_{z,e}=0$.

Continuity of $P'$ at $r=R$ gives $A'=AR^{2m}$. Continuity of $\xi_r$ follows from
Eq.~\eqref{eq:dpdr}, with $\xi_r=Q^{-1}dP'/dr$:
\begin{equation}
\xi_r(R^-) = \frac{mAR^{m-1}}{\rho_i(\Omega_i^2-\omega_{A,i}^2)}, \qquad
\xi_r(R^+) = \frac{-mA'R^{-m-1}}{\rho_e(\Omega_e^2-\omega_{A,e}^2)}.
\end{equation}
Substituting $A'=AR^{2m}$ and equating the two,
\begin{equation}
\frac{mAR^{m-1}}{\rho_i(\Omega_i^2-\omega_{A,i}^2)} = \frac{-mAR^{m-1}}{\rho_e(\Omega_e^2-\omega_{A,e}^2)}.
\end{equation}
The common factor $mAR^{m-1}$ is non-zero for any genuine solution and cancels. This leaves
$\rho_e(\Omega_e^2-\omega_{A,e}^2)=-\rho_i(\Omega_i^2-\omega_{A,i}^2)$, that is
\begin{equation}
\rho_i\Omega_i^2 + \rho_e\Omega_e^2 = \rho_i\omega_{A,i}^2+\rho_e\omega_{A,e}^2.
\end{equation}
With $\Omega_e=\omega$ (since $v_{z,e}=0$), $\omega_{A,i}^2=k_z^2v_{A,i}^2$ and
$\omega_{A,e}^2=k_z^2v_{A,e}^2$, this is the flow-generalized kink dispersion relation
\begin{equation}
\rho_i\Omega_i^2 + \rho_e\omega^2 = k_z^2\left(\rho_iv_{A,i}^2+\rho_ev_{A,e}^2\right),
\qquad \Omega_i \equiv \omega-k_zv_{z,i}.
\label{eq:TTdispersion}
\end{equation}
It is a quadratic equation $a\omega^2+b\omega+c=0$ with
\begin{equation}
a=\rho_i+\rho_e,\quad b=-2\rho_i\omega_{f,i},\quad
c=\rho_i\omega_{f,i}^2-k_z^2(\rho_iv_{A,i}^2+\rho_ev_{A,e}^2).
\label{eq:abc}
\end{equation}
For $v_{z,i}=0$ it gives the classical kink frequency
$\omega_k=k_z\sqrt{(\rho_iv_{A,i}^2+\rho_ev_{A,e}^2)/(\rho_i+\rho_e)}$. It is the analogue
for the kink mode of the sausage/kink dispersion relation that \citet{Sadeghi2021} solve
numerically (their Eq.~20) for the slow/cusp continuum under magnetic-pore conditions. The
two differ in the continuum and the boundary condition ($B_{z,e}=0$ in their pore model, a
general external field here), but share the same quadratic structure in $\Omega$.

The thresholds of Sec.~\ref{sec:instability} follow by solving $c=0$ and $b^2-4ac=0$ for
$v_{z,i}$. Setting $c=0$ and using $\omega_{f,i}=k_zv_{z,i}$,
\begin{equation}
\rho_ik_z^2v_{z,i}^2 = k_z^2(\rho_iv_{A,i}^2+\rho_ev_{A,e}^2)
\;\;\Longrightarrow\;\;
v_{z,i}^2 = v_{A,i}^2+\frac{\rho_e}{\rho_i}v_{A,e}^2,
\end{equation}
so that the onset of the negative-energy wave occurs at
\begin{equation}
U_c \equiv v_{z,i}\big|_{c=0} = v_{A,i}\sqrt{1+\frac{\rho_e}{\rho_i}\frac{v_{A,e}^2}{v_{A,i}^2}}.
\label{eq:Uc}
\end{equation}
For $U>U_c$, the two roots of Eq.~(\ref{eq:TTdispersion}) have the same sign; one of them
corresponds to a negative-energy wave. In a dissipative plasma, this negative-energy wave
can couple to the resonant continuum and drive the resonant flow instability
\citep{Andries2001}. The condition $c=0$ therefore marks the onset of the negative-energy
wave, while the instability itself requires, in addition, a dissipative resonant coupling.

Within Eq.~(\ref{eq:TTdispersion}) itself both roots stay real up to $U_{KH}$. For the KH
threshold, expanding
$b^2-4ac=4\rho_i^2\omega_{f,i}^2-4(\rho_i+\rho_e)[\rho_i\omega_{f,i}^2-k_z^2(\rho_iv_{A,i}^2+\rho_ev_{A,e}^2)]$
and setting it to zero, the $\rho_i^2\omega_{f,i}^2$ terms combine into a single term in
$\rho_i\rho_e\omega_{f,i}^2$:
\begin{equation}
\rho_i\omega_{f,i}^2\big[\rho_i-(\rho_i+\rho_e)\big] = -(\rho_i+\rho_e)k_z^2(\rho_iv_{A,i}^2+\rho_ev_{A,e}^2)
\end{equation}
\begin{equation}
\Longrightarrow\quad
\rho_i\rho_e\,\omega_{f,i}^2 = (\rho_i+\rho_e)k_z^2(\rho_iv_{A,i}^2+\rho_ev_{A,e}^2),
\end{equation}
using $\rho_i-(\rho_i+\rho_e)=-\rho_e$. Solving for $v_{z,i}$,
\begin{equation}
U_{KH} \equiv v_{z,i}\big|_{b^2-4ac=0} = \sqrt{\frac{(\rho_i+\rho_e)(\rho_iv_{A,i}^2+\rho_ev_{A,e}^2)}{\rho_i\rho_e}}.
\label{eq:UKH}
\end{equation}
For our fiducial parameters ($\rho_i/\rho_e=3$), $U_c = 1.41\,v_{A,i}$ and
$U_{KH}=2.83\,v_{A,i}$. The definition of $Q$ in Eq.~\eqref{eq:Qdef} and the thin-tube
relation (\ref{eq:TTdispersion}) do not contain $v_S$, so both hold for any plasma beta,
in particular for $\beta=0.36$ used in Sec.~\ref{sec:numerics}. Hence $U_c<U_{KH}$, and
our worked numerical examples ($v_{z,i}=0.3\,v_{A,i}$) lie in the stable regime. This
agrees with the numerical finding of \citet{Sadeghi2021} that, for realistic magnetic-pore
flow speeds, the resonant instability is avoided in their model. The upflows observed in a
pore are of the order of the Alfv\'en speed, with a mean of about $0.7\,v_A$ and peaks above
$v_A$ \citep{Grant2015}. They are therefore below $U_c$, but not far below it for the
density contrast considered here. The resonant instability we describe here
requires $v_{z,i}>U_c$ and will therefore not appear for flows below this
threshold, such as the quiescent (steady) siphon flows observed in typical
coronal loops.

\subsubsection{Validating the thin-tube approximation}
\label{sec:tt_vs_exact}

Eq.~(\ref{eq:TTdispersion}) is a leading-order result in $k_zR$. We test how well it
performs away from the strict $k_zR\ll1$ limit. Consider a sharp (zero-width) boundary at
$r=R$: the equilibrium is uniform on each side, there is no continuous transition layer and
hence no resonant continuum. The full Bessel solutions of Sec.~\ref{sec:governing} can then
be matched exactly at any $k_zR$. Matching $P'$ and $\xi_r$ at $r=R$ with the full
$J_m/I_m$ (interior, regular) and $K_m$ (exterior, decaying) solutions, as in
Sec.~\ref{sec:dispersion} but without the small-argument limit, gives a transcendental
dispersion relation. We solve it numerically for the fundamental kink branch over a range
of $k_zR$, using Eq.~(\ref{eq:TTdispersion}) as the initial guess at each point.

\begin{figure}[t]
\centering
\includegraphics[width=\columnwidth]{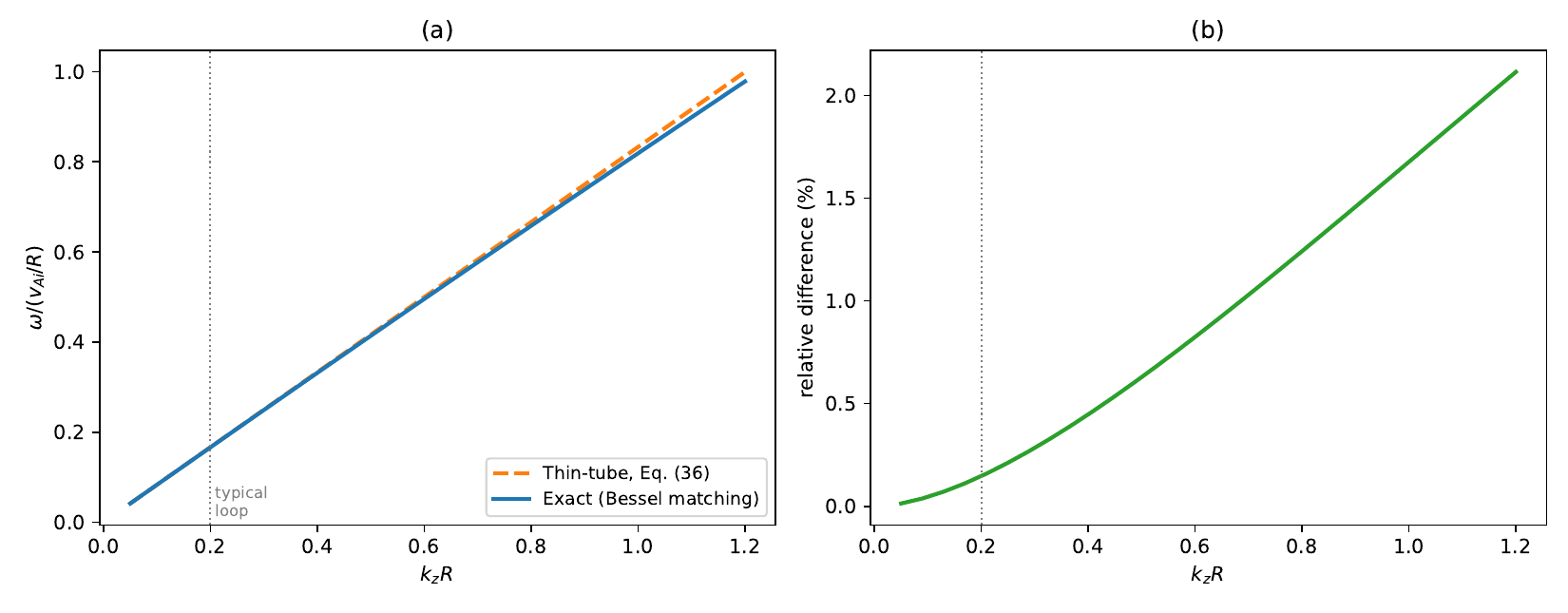}
\caption{(a) Exact kink frequency at a sharp boundary (solid) versus the thin-tube prediction of Eq.~(\ref{eq:TTdispersion}) (dashed), as a function of $k_zR$. (b) Relative difference between the two, growing from $<0.1\%$ at $k_zR=0.2$ to $\sim2\%$ at $k_zR=1.2$.}
\label{fig:tt_vs_exact}
\end{figure}

Figure~\ref{fig:tt_vs_exact} shows the result. The exact and thin-tube frequencies agree to
better than $0.1\%$ at $k_zR\sim0.2$, the regime relevant to real coronal loop fundamental
modes. The discrepancy grows smoothly and monotonically to $\sim2\%$ at $k_zR\sim1.2$, with
no branch jump or discontinuity. Eq.~(\ref{eq:TTdispersion}) is therefore quantitatively
reliable in the parameter regime used in this paper.

The comparison of Fig.~\ref{fig:tt_vs_exact} validates the thin-tube dispersion relation
at a sharp boundary, where no resonant layer is present. The calculation uses the fiducial equilibrium with a zero-width boundary. A complete eigenvalue solution for
the smooth equilibrium would also require matching across the resonant layer at \(r_A\).
For realistic \(k_zR\sim1\) this layer lies inside the integration interval, and a direct
numerical search is attracted to the resonance rather than to the true damped eigenvalue.
The correct approach is the analytic connection formula across the resonance, as used by
\citet{Sakurai1991} and \citet{Sadeghi2021} and first derived for flowing plasmas by
\citet{Goossens1992}. For the present equilibrium, with an axial magnetic field and a field-aligned flow, this connection formula reduces to the simple condition that the Eulerian perturbation of total pressure is conserved across the resonance (see Eq.~(39) of \citealt{Goossens1992}; for the stationary case, see their Eq.~(35)). This is a well-defined numerical task that we leave for future work.
It does not affect the local analytic results of Secs.~\ref{sec:vorticity}
and~\ref{sec:governing}.
\section{The Second Radius with $S_z=0$}
\label{sec:criterion}

The numerical check of Sec.~\ref{sec:numerics} uses a single equilibrium and confirms only
the primary mechanism for $S_z=0$, namely $\Omega=0$. Eq.~(\ref{eq:Qprime14}) contains a
second factor that could vanish independently. Whether it does, and under what conditions,
is not settled by the algebra alone. We address it here.

When $L_{B_z}=0$, Eq.~(\ref{eq:Qprime14}) shows that we can factorize $Q'(r)$ as
\begin{equation}
Q'(r)=\Omega\,(\Omega\rho_0'-2k_z\rho_0v_z')=\Omega\,g(r),\qquad
g(r)=\Omega\rho_0'-2k_z\rho_0v_z'.
\end{equation}
$g(r)$ is the shear factor. The first factor $\Omega$ vanishes at the position $r_c$ studied
in Sec.~\ref{sec:regular}. This is the primary mechanism. It occurs for any smooth monotonic
flow profile and requires no special condition on the density or flow gradients, provided
$\omega$ lies in the range of $\omega_f(r)$ so that $r_c$ exists. The second factor $g(r)$
can also vanish independently, but only under conditions on the relative widths of the
density and flow transition layers. This is the secondary mechanism. By activation we mean
that $g(r)$ has a root inside the non-uniform layer, so that a second radius with $S_z=0$
exists. Activation is the subject of this section.

\subsection{Shape-Independent Proof of Activation}
\label{sec:activation_proof}

\begin{figure}[ht]
\centering
\includegraphics[width=\columnwidth]{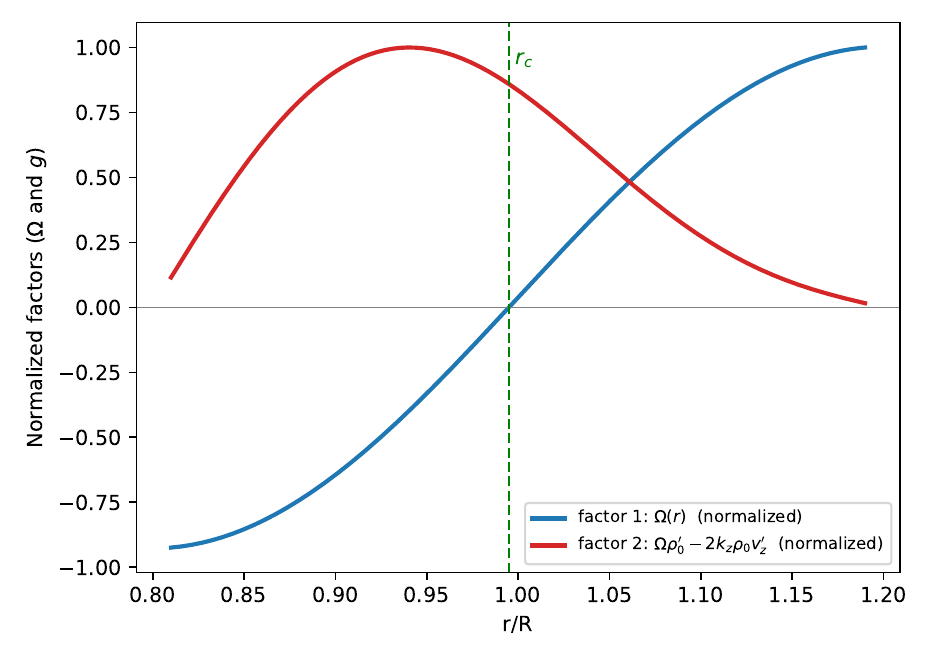}
\caption{
Factorizations of \(Q'(r)=\Omega\,g\) into its two factors \(\Omega(r)\) (blue) and \(g(r)=\Omega\rho_0'-2k_z\rho_0v_z'\) (red), both normalized to their maximum absolute value, for the equal-width fiducial profile (\(l_v=l_\rho=0.4R\)).}
\label{fig:vortcheck}
\end{figure}

Suppose first that the density and flow profiles have the same transition shape and differ
only in amplitude, as for the sine profiles of Sec.~\ref{sec:Equilibrium_Profiles} with
\(l_v=l_\rho\). Then \(v_z\) is a linear function of \(\rho_0\), and the shear factor \(g=\Omega\rho_0'-2k_z\rho_0v_z'\) can be written as
\begin{equation}
g = \rho_0' \left[ \omega + k_z a \rho_e - 3 k_z a \rho_0 \right],
\label{eq:g_equal}
\end{equation}
where $a=v_{z,i}/(\rho_i-\rho_e)$. For \(\rho_i>\rho_e\) we have \(\rho_0'<0\), and \(g\) cannot change sign inside the layer if \(\omega<2\rho_e\omega_{f,i}/(\rho_i-\rho_e)\). For \(\rho_i/\rho_e=3\) this is \(\omega<\omega_{f,i}\), the range of \(\omega\) for which \(r_c\) exists. The secondary mechanism is then inactive for this contrast at
\(l_v=l_\rho\), whatever the flow amplitude, as Fig.~\ref{fig:vortcheck} confirms
for the fiducial equilibrium (\(\rho_i/\rho_e=3\), \(l_v=l_\rho=0.4R\),
\(v_{z,i}/v_{A,i}=0.3\), \(\omega=0.09\)). For larger contrasts the condition is more restrictive
(Sec.~\ref{sec:onset_threshold}). Amplitude alone is therefore not the
control parameter; the profile shape is. Independent widths \(l_v\) and \(l_\rho\) break
the degeneracy. Since density and flow are maintained by different physical processes in
the solar atmosphere, there is no reason for them to share the same transition width.

We now show that activation occurs for any smooth monotonic profile pair once \(l_v\) is
sufficiently small compared with \(l_\rho\). The argument is a scaling one and does not
depend on the detailed shape of either profile. Consider the shear factor \(g(r)\) at two
points. Deep inside the flow layer, near \(r=R\), the flow shear \(v_z'\) scales as
\(1/l_v\) and becomes arbitrarily large as \(l_v\to0\); since the density gradient
\(\rho_0'\) remains finite there, the shear term dominates and \(g(R)\to+\infty\). Far
from the flow layer, at a fixed radius \(r_1>R\) inside the density transition, both
\(v_z\) and \(v_z'\) tend to zero as \(l_v\to0\); there \(g(r_1)\to\omega\rho_0'(r_1)<0\)
for \(\omega>0\). The shear factor therefore changes sign between \(r_1\) and \(R\) once
\(l_v\) is small enough, and by continuity it must vanish at some intermediate radius.
This establishes activation for any smooth monotonic profile pair in the limit
\(l_v\ll l_\rho\). The onset threshold is shape-dependent and is computed below for the
sine family.

\subsection{Onset Threshold and Density Contrast}
\label{sec:onset_threshold}
By onset threshold we mean the value
of \(l_v/l_\rho\) at which \(g\) first has a root inside the layer. It is set
by the next-order term in the expansion of the flow and density profiles
away from the limit \(l_v\ll l_\rho\). We compute it for the sine family as
a worked example. For $R+l_v/2<r<R+l_\rho/2$, a region that exists only if
$l_v<l_\rho$, the sine profile gives exactly $v_z'=0$ and $\Omega=\omega$, so
$g=\omega\rho_0'(r)<0$ there for any \(\omega>0\). At \(r=R\), in the limit
\(\omega\to\omega_{f,i}\),
\begin{equation}
g(R) \to \frac{\pi\omega_{f,i}}{2}\left[\frac{\rho_i+\rho_e}{l_v}
- \frac{\rho_i-\rho_e}{2l_\rho}\right],
\label{eq:gR}
\end{equation}
which is positive provided
\begin{equation}
l_v < \frac{2(\rho_i+\rho_e)}{\rho_i-\rho_e}\,l_\rho .
\label{eq:threshold}
\end{equation}
For $\rho_i/\rho_e=3$ the right-hand side is $4\,l_\rho$. The value therefore
depends on the density contrast and not only on the ratio of the layer widths.
Eq.~(\ref{eq:threshold}) is specific to the sine family and must be re-derived
for any other shape.

\begin{figure}[t]
\centering
\includegraphics[width=\columnwidth]{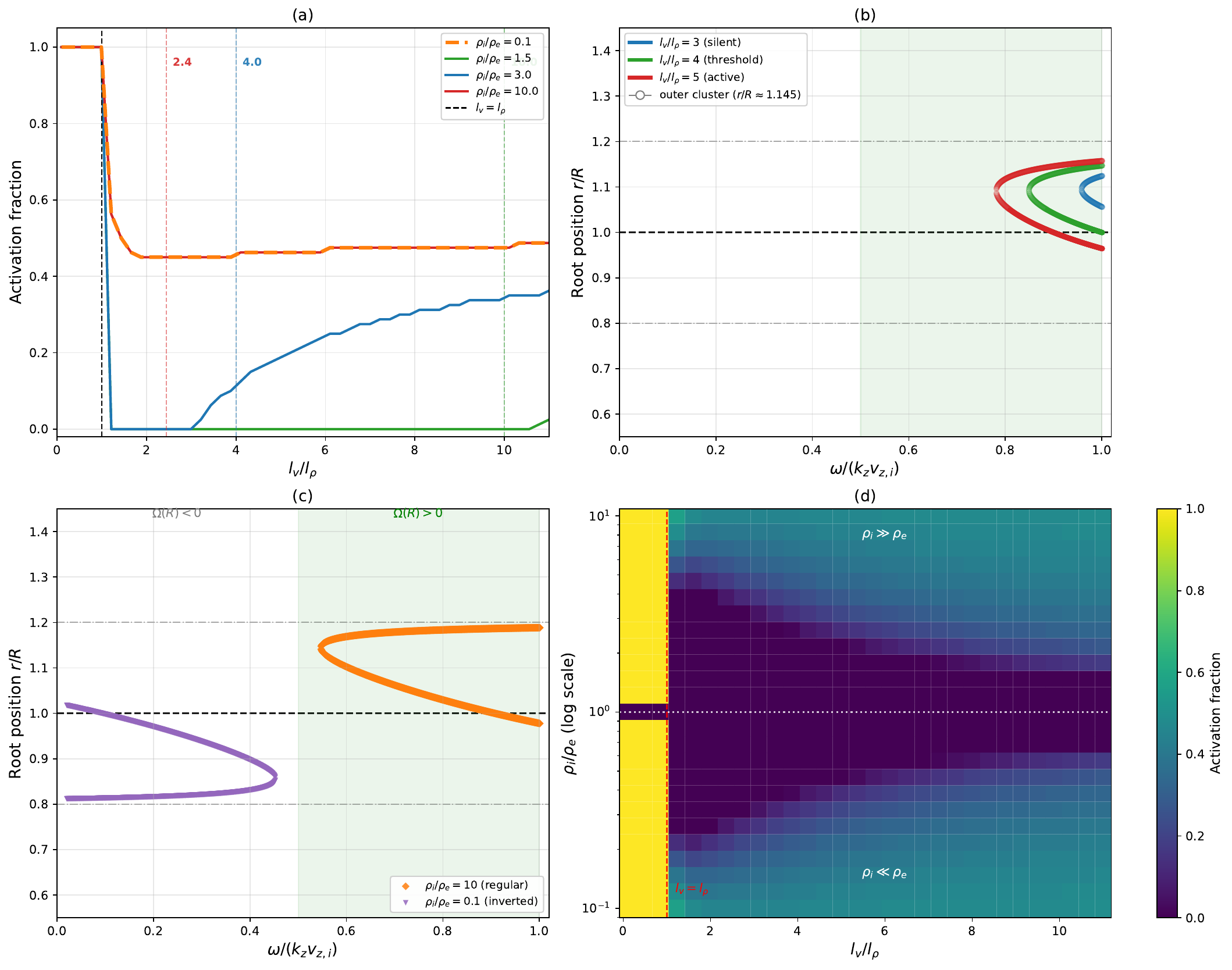}
\caption{
Secondary \(S_z=0\) mechanism.
(a) Activation fraction versus \(l_v/l_\rho\) for four density contrasts.
(b) Roots of \(g(r)=0\) for \(\rho_i/\rho_e=3\) at \(l_v/l_\rho=3,4,5\). Solid curves show the main branch, faint curves show the outer cluster.
(c) Regular versus inverted contrast at \(l_v/l_\rho=3\).
(d) Activation map in the \((\rho_i/\rho_e,l_v/l_\rho)\) plane.
}
\label{fig:root_migration_combined}
\end{figure}

A comprehensive view of the secondary \(S_z=0\) mechanism across the full parameter
space is presented in Fig.~\ref{fig:root_migration_combined}, computed for the fiducial
flow amplitude \(v_{z,i}/v_{A,i}=0.3\). Panel (a) shows the activation fraction
(the fraction of the \(\omega\)-window in which the shear factor \(g\) has a root) as a function
of \(l_v/l_\rho\), for four density contrasts (\(\rho_i/\rho_e = 0.1, 1.5, 3, 10\)) spanning the range \(0.1\)--\(10\). The vertical dashed
lines mark the analytical thresholds \(l_v=F\,l_\rho\) with \(F=2(\rho_i+\rho_e)/(\rho_i-\rho_e)\)
for contrasts 10, 3, and 1.5; the agreement with the numerical curves confirms Eq.~(\ref{eq:threshold}). The threshold for the inverted contrast $\rho_i/\rho_e=0.1$ coincides with that for $\rho_i/\rho_e=10$ (since $|F|$ is identical), and is therefore not drawn separately.
Three regimes are visible. For \(l_v\lesssim l_\rho\) the mechanism is active for every contrast
(first regime). For \(l_\rho\lesssim l_v\lesssim F l_\rho\) only the inverted contrast remains
partially active (silent window). For \(l_v\gtrsim F l_\rho\) the mechanism is active again,
and larger contrast activates it at smaller \(l_v/l_\rho\) (second regime).

Panel (b) of Fig.~\ref{fig:root_migration_combined} shows the root positions of
\(g(r)=0\) for \(\rho_i/\rho_e=3\) at three layer widths. At \(l_v/l_\rho=3\)
(blue), which lies in the silent window \(1<l_v/l_\rho<F=4\), no root exists
for generic values of \(\omega\). Roots appear only near the upper edge of the
flow-frequency range, at \(\omega/(k_zv_{z,i})\gtrsim0.96\), at radii
\(r/R\approx1.08\text{--}1.10\), where the negative term \(\Omega\rho_0'\) can
marginally offset the shear term. These limiting roots do not constitute an
active regime: they occupy a very small fraction of the sampled
\(\omega\)-window, and the activation fraction in panel~(a) is zero in the
sampled window (\(0.05\le\omega/(k_zv_{z,i})\le0.95\)), which excludes the upper
boundary. At \(l_v/l_\rho=4\) (green), the roots appear first as a pair near
\(r/R\approx1.08\text{--}1.10\) for \(\omega/(k_zv_{z,i})\gtrsim0.85\). As
\(\omega\) increases, the inner branch migrates inward and reaches the center
of the layer \(r=R\) exactly at \(\omega/(k_zv_{z,i})=1.000\), consistent with
Eq.~\eqref{eq:threshold_general}. At \(l_v/l_\rho=5\) (red), above the threshold,
the pair appears near \(r/R\approx1.08\text{--}1.10\) for
\(\omega/(k_zv_{z,i})\gtrsim0.78\), and the inner branch crosses \(r=R\) at
\(\omega/(k_zv_{z,i})=0.900\), again as predicted by
Eq.~\eqref{eq:threshold_general}. The numerical solution of \(g(R,\omega)=0\)
by direct root-finding confirms both crossing values to machine precision. In
the last two cases, for a given \(\omega\), \(g(r)\) has more than one zero
within the density layer; Fig.~\ref{fig:root_migration_combined}b shows both
the main branch near \(r=R\) and the outer cluster near \(r/R\approx1.145\),
and the branch that reaches \(r=R\) at \(\omega/(k_zv_{z,i})=0.9\) is the main
one predicted by Eq.~\eqref{eq:threshold_general}.

Fig.~\ref{fig:root_migration_combined}c illustrates the mirror symmetry between regular
(\(\rho_i/\rho_e=10\), orange) and inverted (\(\rho_i/\rho_e=0.1\), purple)
contrasts at \(l_v/l_\rho=3\). For the regular case, a root exists only for
\(\omega/(k_zv_{z,i})\gtrsim0.55\), that is, only when \(\Omega(R)>0\). In this regime the balance
is not between \(\Omega\) and \(g\) but between the two terms of \(g\) itself: the negative
density-gradient term \(\Omega\rho_0'\) is offset by the positive shear term \(-2k_z\rho_0v_z'\),
which requires \(\Omega>0\) somewhere in the layer. For the inverted contrast, the density gradient
reverses sign (\(\rho_0'>0\)), so the same balance now requires \(\Omega<0\), i.e.\ a negative-energy
wave \citep{Joarder1997,Tirry1998}. The roots therefore appear only in the lower half of the
\(\omega\)-window, and their migration is the mirror image of the regular case. The two curves
approach but never reach \(\omega/(k_zv_{z,i})=0.5\) from either side, because at that point
\(\Omega(R)=0\) and the density-gradient term \(\Omega\rho_0'\) vanishes at \(r=R\). At \(l_v/l_\rho=3\), the activation
fractions are equal for both contrasts, which is why the two curves in panel (a) coincide at this width.

Panel (d) condenses all of this information into a map of the \((\rho_i/\rho_e, l_v/l_\rho)\) parameter space. The red dashed line marks the first
threshold \(l_v=l_\rho\); the white dotted line marks the symmetry axis \(\rho_i=\rho_e\).
Outside the silent window, the symmetry about the horizontal line \(\rho_i/\rho_e=1\) demonstrates that the mechanism depends only
on the magnitude of the density contrast and not on its sign. Within the silent window
(\(1<l_v/l_\rho<F\)), this symmetry is broken: the inverted contrast remains partially active,
while the regular contrast is not.

Eq.~(\ref{eq:threshold}) is derived in the limit \(\omega\to\omega_{f,i}\), near the upper edge of the flow-frequency range. For generic \(\omega\) within this range, the condition \(g(R)>0\) for the sine family reads
\begin{equation}
\frac{l_v}{l_\rho} < \frac{\rho_i+\rho_e}{\rho_i-\rho_e}\,\frac{k_zv_{z,i}}{\omega-k_zv_{z,i}/2}.
\label{eq:threshold_general}
\end{equation}
For $\omega=\omega_{f,i}$ this is Eq.~(\ref{eq:threshold}). For $\omega$ in the Alfv\'en
continuum the threshold depends on the flow amplitude and is smaller. For $\rho_i/\rho_e=3$,
$\omega\simeq0.68$ (the flow-modified kink frequency for the fiducial parameters) and the fiducial normalization, it is $l_v/l_\rho<0.58$ for
\(v_{z,i}=0.3\,v_{A,i}\) and $l_v/l_\rho<0.09$ for \(v_{z,i}=0.05\,v_{A,i}\).
\citet{Terradas2010} found that the effect of the flow on resonant damping is weak when $l_\rho\lesssim l_v$. The second radius with \(S_z=0\), in contrast, appears when the flow layer is thinner than the density layer ($l_v\lesssim l_\rho$). We do not examine here whether the damping is then also strongly modified.

For larger $l_v$, \(g(R)<0\). Outside the density layer but inside the flow layer
$\rho_0'=0$ and \(g=-2k_z\rho_0v_z'>0\). Hence \(g\) again changes sign between these regions,
and a root exists. This is the second activation regime. Eq.~(\ref{eq:threshold}) is the
value of \(l_v/l_\rho\) at which \(g(R)\) changes sign. It is not necessarily the exact onset of
the second regime, because roots can occur at \(r\ne R\).

For a wave propagating against the flow
($k_z<0$ for \(\omega>0\)), \(\Omega=\omega+|k_z|v_z>0\) everywhere. Then $r_c$ does not
exist and there is no negative-energy wave. For constant $B_z$ and monotonically
decreasing $\rho_0$ and $v_z$, the shear factor \(g=\Omega\rho_0'+2|k_z|\rho_0v_z'\)
is negative everywhere, so $Q'=\Omega g$ has no zero. Neither mechanism for \(S_z=0\)
is active for waves propagating against the flow. This is confirmed numerically in
Sec.~\ref{sec:numerics}.

\section{Numerical Result}
\label{sec:numerics}

Sections~\ref{sec:vorticity}--\ref{sec:governing} make three verifiable statements. The radii
$r_c$ and $r_A$ are generically distinct. The governing equation is smooth through $r_c$ and
singular through $r_A$. $S_z$ computed from an actual wave solution vanishes at $r_c$. We
test all three by solving Eq.~(\ref{eq:master}) numerically.

We use a coronal-loop-like equilibrium with density contrast $\rho_i/\rho_e=3$, constant
$B_z$, internal flow $v_{z,i}=0.3\,v_{A,i}$ (a sub-Alfv\'enic flow, compare the upflows
observed by \citealt{Grant2015} in a pore), a sine transition layer of width $l=0.4R$, and
the fundamental kink mode ($m=1$, $k_zR=1$). We adopt $\gamma=5/3$ and $v_S^2 = 0.3\,v_A^2$,
corresponding to a plasma beta of $\beta = 0.36$. We integrate the first-order system of
Eqs.~(\ref{eq:dpdr}) and~(\ref{eq:divB}), equivalent to Eq.~\eqref{eq:master}, using an
adaptive Runge--Kutta (RK45) scheme over a domain that encompasses both transition layers.

The solutions are integrations of Eq.~(\ref{eq:master}) with fixed initial conditions. The
properties we test (regularity at $r_c$, the zero of $S_z$, the non-zero $Z_z$) are
properties of the equation and hold for any solution. The ratio
$|Z_z(r_c)|/\max|Z_z|$ depends on the chosen solution, that is on the integration constants,
because the equation is of second order. For the fiducial case we find values between
$0.94$ and $1.00$ for the initial conditions we tried. The ratio does not depend on the
normalization of the solution and, at fixed \(\omega/(k_zv_{z,i})\), depends only weakly on
$v_{z,i}$ (Table~\ref{tab:zz_ratio}). Tables~\ref{tab:zz_ratio} and~\ref{tab:contrast} use
the same initial condition.

\begin{figure}[t]
\centering
\includegraphics[width=\columnwidth]{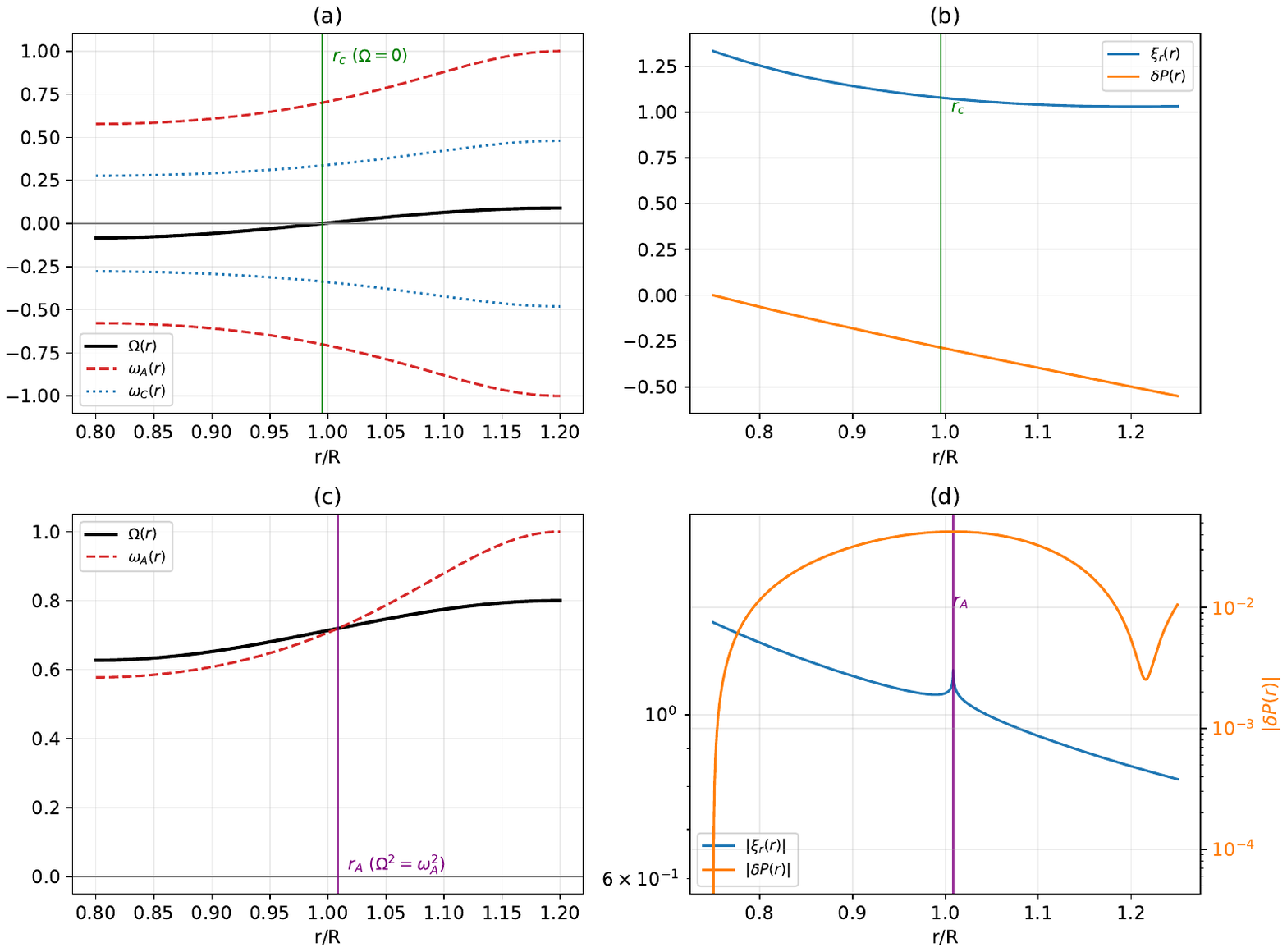}
\caption{
(a,b) Case 1: \(\Omega=0\) at \(r_c\), with smooth \(\xi_r\) and \(P'\).
(c,d) Case 2: Alfv\'en resonance at \(r_A\); \(|\xi_r|\) develops a logarithmic singularity while \(|P'|\) remains smooth.
}
\label{fig:critvsres}
\end{figure}

\begin{figure}[t]
\centering
\includegraphics[width=\columnwidth]{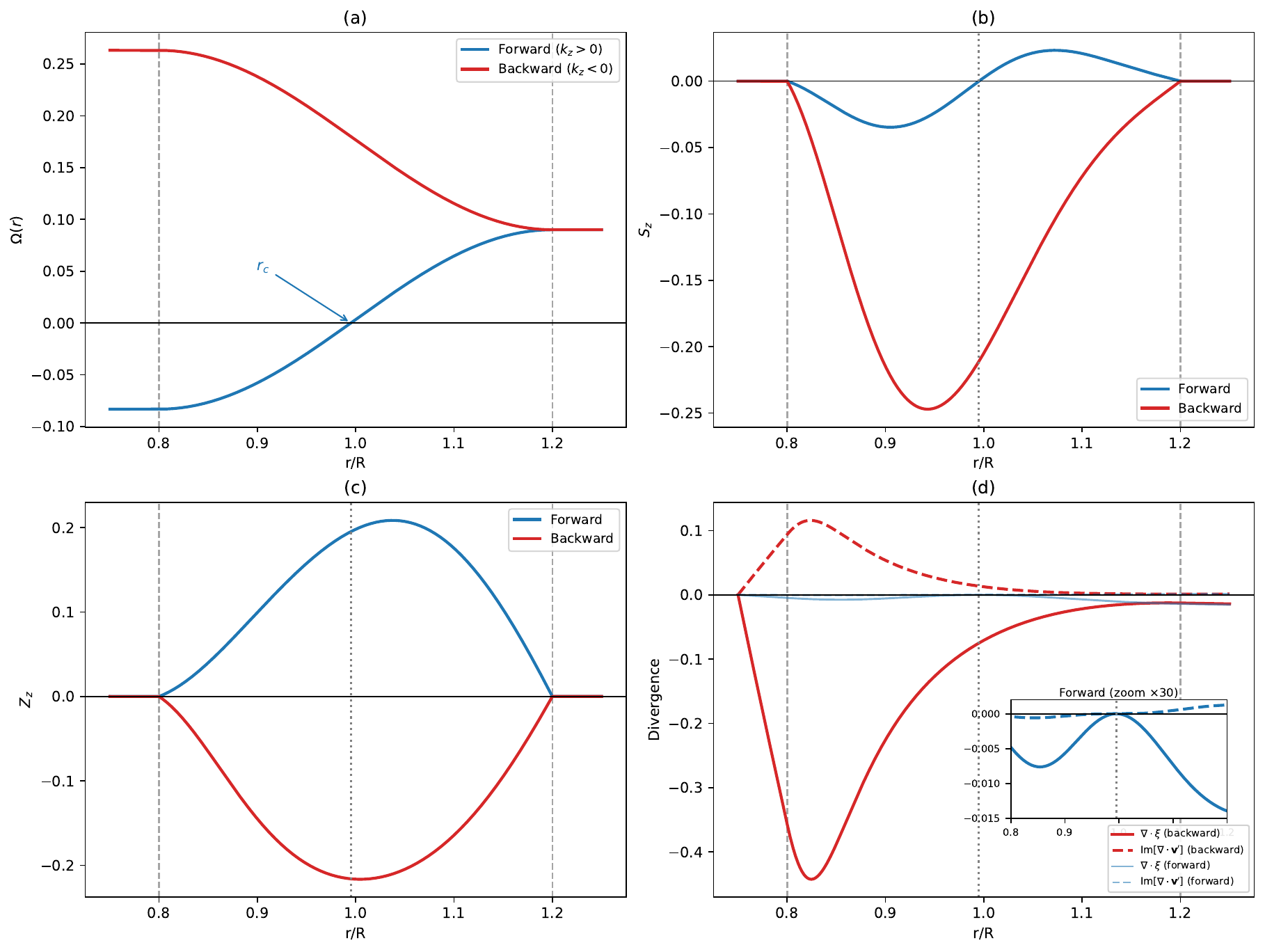}
\caption{
Forward (blue) versus backward (red) propagation in the fiducial equilibrium.
(a) Doppler-shifted frequency \(\Omega_\pm(r)\).
(b) Field-aligned component \(S_z\).
(c) Vorticity \(Z_z\).
(d) Divergences \(\nabla\cdot\vect\xi\) (solid) and \(\mathrm{Im}[\nabla\cdot\vect v']\) (dashed). The main panel shows both directions; the inset zooms in on the forward wave (blue), whose divergences are about \(30\times\) smaller in amplitude.
}
\label{fig:fwd_bwd}
\end{figure}

\begin{figure}[t]
\centering
\includegraphics[width=\columnwidth]{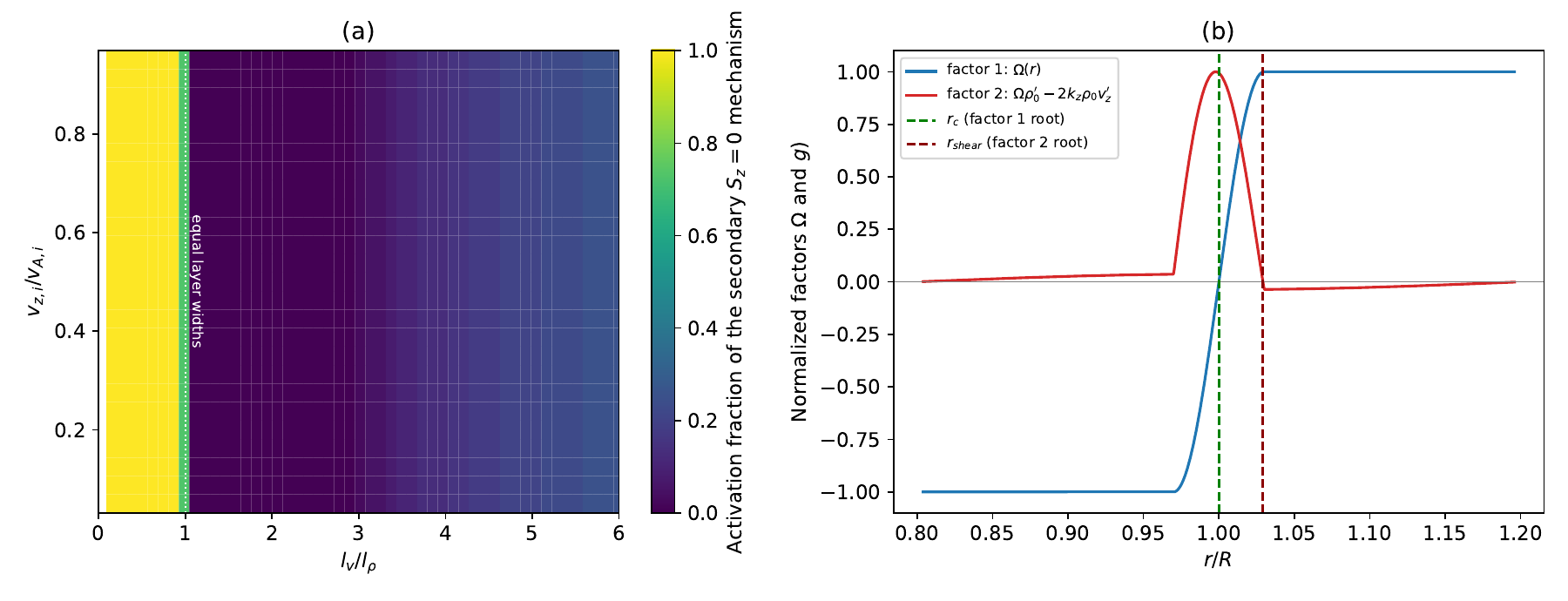}
\caption{
(a) Activation fraction of the secondary \(S_z=0\) mechanism versus \(l_v/l_\rho\) and \(v_{z,i}/v_{A,i}\), for \(\rho_i/\rho_e=3\).
(b) Spatial profiles of the two factors of \(Q'(r)=\Omega(r)g(r)\) for an active example.
}
\label{fig:scan}
\end{figure}

\begin{figure}[t]
\centering
\includegraphics[width=\columnwidth]{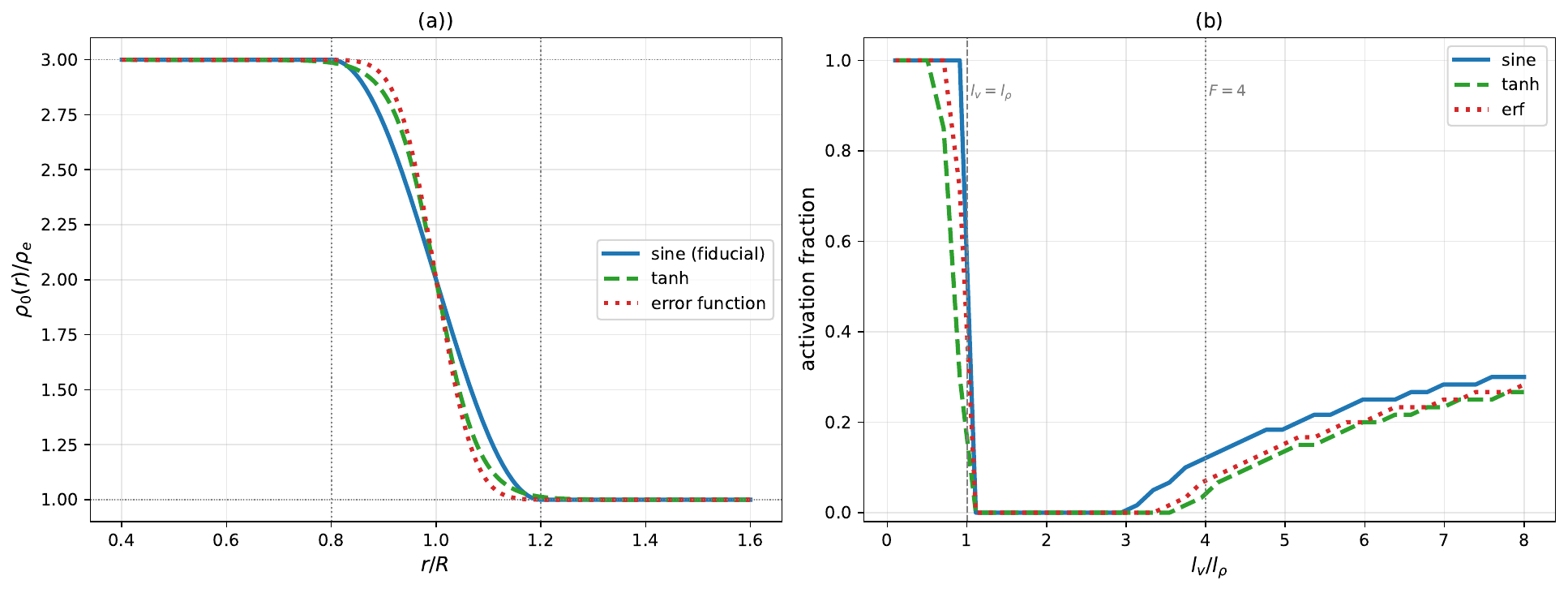}
\caption{(a) Density profiles for the three transition shapes: sine, hyperbolic tangent, and error function, with \(\rho_i/\rho_e=3\). (b) Activation fraction of the secondary \(S_z=0\) mechanism versus \(l_v/l_\rho\) for the three profiles, demonstrating the robustness of the activation pattern.}
\label{fig:profile_shapes}
\end{figure}

We consider two representative frequencies, chosen to place $r_c$ or $r_A$ inside the layer.
They are not eigenfrequencies:
\begin{itemize}
\item $\omega_1 = 0.09$: this places the point $r_c$ (where $\Omega = 0$) inside the
inhomogeneous layer.
\item $\omega_2 = 0.80$: this places the Alfv\'en resonance $r_A$ (where
$\Omega^2 = \omega_A^2$) inside the inhomogeneous layer.
\end{itemize}
Our results show that:
\begin{itemize}[leftmargin=*, itemindent=0pt]
\item Root-finding locates $r_c=0.9950\,R$ and the Alfv\'en resonance at $r_A=1.0085\,R$.
The two radii are distinct.
\item Direct integration of Eq.~(\ref{eq:master}) on the real $r$-axis through \(r_c\) yields smooth, finite profiles for both \(\xi_r(r)\) and \(P'(r)\) (Fig.~\ref{fig:critvsres}, top panels). This confirms that \(\Omega=0\) is a regular point of the governing equation. In contrast, integrating through the Alfv\'en resonance \(r_A\) (regularized with a small negative \(\mathrm{Im}(\omega)\)) produces the expected sharp, logarithmically divergent peak in \(\xi_r\) (Fig.~\ref{fig:critvsres}, bottom panels), while \(P'\) remains finite.
\item Figure~\ref{fig:fwd_bwd} shows the forward ($k_z>0$, blue) and backward
($k_z<0$, red) propagation in the fiducial equilibrium of
Sec.~\ref{sec:numerics} ($\rho_i/\rho_e=3$, $l_\rho=l_v=0.4R$,
$v_{z,i}/v_{A,i}=0.3$, $m=1$, $k_zR=1$), computed for the fiducial frequency
$\omega_1=0.09$. Panel (a) shows the Doppler-shifted frequency \(\Omega_\pm(r) = \omega \mp |k_z|v_z(r)\) for forward (\(k_z>0\)) and backward (\(k_z<0\)) propagation. Since \(v_z(r)\) decreases monotonically from the interior to the exterior, \(\Omega_+\) increases across the layer, starting from a negative value and crossing zero at \(r_c\). In contrast, \(\Omega_-\) decreases with \(r\) but remains strictly positive everywhere because \(\omega>0\). Consequently, no \(r_c\) exists for the backward wave. This is the kinematic origin of the fundamental asymmetry between the two propagation directions.
\item Figure~\ref{fig:fwd_bwd}b displays the field-aligned component \(S_z = (\nabla\times\vect\xi)_z\). For the forward wave, \(S_z\) exhibits its only internal zero exactly at \(r_c\) (the primary \(\Omega=0\) mechanism). It reaches a positive maximum near \(1.1\,R\) and returns to zero at the outer boundary of the layer (\(r=1.2\,R\)). For the backward wave, as proven in Sec.~\ref{sec:onset_threshold}, neither mechanism is active; \(\Omega_-\) never vanishes and \(g(r)\) remains negative throughout the layer. Consequently, \(S_z\) has no internal zeros and exhibits only a smooth minimum near \(0.93\,R\).
\item Figure~\ref{fig:fwd_bwd}c shows the vorticity \(Z_z = (\nabla\times\vect v')_z\). At \(r_c\), where \(S_z=0\) for the forward wave, \(Z_z\) reaches close to its maximum in the layer (about \(0.96\) of its peak value). This visually confirms the central result of Sec.~\ref{sec:eulerian}: a vanishing \(S_z\) does not imply a loss of Alfv\'enicity in the velocity field. For the backward wave, \(Z_z\) exhibits a minimum near \(0.93\,R\), mirroring the behavior of \(S_z\).
\item Figure~\ref{fig:fwd_bwd}d illustrates the divergences \(\nabla\cdot\vect\xi\) and \(\mathrm{Im}[\nabla\cdot\vect v']\). For the forward wave (see the inset), both quantities vanish together exactly at \(r_c\), consistent with the analytical identity \(\nabla\cdot\vect v' = -i\Omega\nabla\cdot\vect\xi\) and the fact that \(\nabla\cdot\vect\xi \propto \Omega^2\). For the backward wave, since \(\Omega_- \neq 0\) everywhere, neither divergence vanishes. This panel highlights that the flow-shear correction terms cancel for the divergence but not for the curl, which is why vorticity (and not divergence) serves as the key diagnostic in a flowing medium.
\item We compute $S_z$ from the numerical solution of Eq.~(\ref{eq:master}) and compare it
with Eq.~(\ref{eq:curlpar_const}) evaluated on the same fields. $S_z$ crosses zero at
$r=0.9949\,R$, which matches $r_c$ to within grid resolution. The factorization \(Q'=\Omega g\) shown in Fig.~\ref{fig:vortcheck} confirms that this zero is produced by the factor \(\Omega\), consistent with $\Omega=0$ always being a root of $Q'$ when $B_z$ is constant.
\item The two-dimensional parameter scan in Fig.~\ref{fig:scan}(a) maps the activation fraction of the secondary \(S_z=0\) mechanism over the \((l_v/l_\rho, v_{z,i}/v_{A,i})\) plane. The vertical bands show that the activation is independent of the flow amplitude. The two vertical boundaries, at \(l_v=l_\rho\) and \(l_v \approx 4l_\rho\), agree with the analytical thresholds derived in Sec.~\ref{sec:onset_threshold}. Fig.~\ref{fig:scan}(b) provides a concrete active example (\(v_{z,i}/v_{A,i}=0.05\), \(l_v/l_\rho=0.15\)), showing the spatial profiles of the two factors of \(Q'\) and their distinct roots at \(r_c\) and \(r_{shear}\).
\item To test the robustness of the secondary mechanism against the profile shape, we repeat the scan of Sec.~\ref{sec:onset_threshold} using three different transition profiles: the fiducial sine profile, a hyperbolic tangent, and an error function. Fig.~\ref{fig:profile_shapes}a shows that all three profiles are smooth and monotonic, fulfilling the conditions assumed in the scaling argument of Sec.~\ref{sec:activation_proof}. As demonstrated in Fig.~\ref{fig:profile_shapes}b, the activation fraction follows the exact same qualitative pattern for all three shapes: full activation for \(l_v\lesssim l_\rho\), a silent window, and re-activation for \(l_v/l_\rho\sim F\). This confirms the general scaling argument and the robustness of the mechanism. The exact onset threshold near \(l_v=l_\rho\) is mildly shape-dependent, consistent with the fact that Eq.~(\ref{eq:threshold}) was derived specifically for the sine family.
\item Table~\ref{tab:contrast} summarizes the sensitivity of our results to the density contrast, considering values from \(\rho_i/\rho_e=0.1\) to \(10\). We test two scenarios: fixing the flow amplitude (\(v_{z,i}\approx0.17\)) and fixing the Alfv\'enic Mach number (\(v_{z,i}/v_{A,i}=0.30\)). In the first case, \(r_c\) remains at \(0.995\,R\) and the ratio \(|Z_z(r_c)|/\max|Z_z|\) is nearly constant (\(0.95\)--\(0.96\)). In the second case, \(r_c\) shifts across the layer. The ratio drops to \(0.272\) at \(\rho_i/\rho_e=10\) (where \(r_c=0.858\,R\) approaches the inner edge) and to \(0.594\) at \(\rho_i/\rho_e=0.1\) (where \(r_c=1.120\,R\) approaches the outer edge). This behavior occurs because \(Z_z(r_c)\propto v_z'(r_c)\), and the local shear decreases towards the edges of the flow layer. Crucially, in all cases, \(S_z\) vanishes at \(r_c\) while \(Z_z\) remains non-zero, and both divergences vanish together.
\end{itemize}
\noindent A full numerical validation of the vorticity across the resonant layer in similar configurations, including both the real and imaginary parts of the perturbed profiles, has been performed by Zhong et al.~(2026, in preparation).
\begin{table}[t]
\centering
\caption{
Normalized residual vorticity at \(r_c\) for several density contrasts, with (a) fixed \(v_{z,i}/v_{A,i}\) and (b) fixed \(v_{z,i}\).
}
\label{tab:contrast}
\begin{tabular}{c|cc|cc}
\hline\hline
 & \multicolumn{2}{c|}{(a) fixed $v_{z,i}/v_{A,i}=0.30$}
 & \multicolumn{2}{c}{(b) fixed $v_{z,i}\approx0.17$} \\
$\rho_i/\rho_e$ & $r_c/R$ & $|Z_z|/\max|Z_z|$
                 & $r_c/R$ & $|Z_z|/\max|Z_z|$ \\
\hline
0.1  & 1.120 & 0.594 & 0.996 & 0.961 \\
1.5  & 1.034 & 0.999 & 0.995 & 0.958 \\
3.0  & 0.995 & 0.957 & 0.995 & 0.957 \\
5.0  & 0.956 & 0.818 & 0.995 & 0.955 \\
10.0 & 0.858 & 0.272 & 0.995 & 0.950 \\
\hline\hline
\end{tabular}
\end{table}

\section{Discussion and Conclusions}
\label{sec:discussion}

Parallel vorticity is widely used in forward modeling and numerical simulations as a signature of the Alfv\'enic character of a resonantly damped mode \citep[e.g.,][]{Goossens2012,Goossens2020}. Our result (Sec.~\ref{sec:eulerian}) shows that in the presence of a field-aligned flow this diagnostic can be misleading. A wave can have \(S_z=(\nabla\times\vect\xi)_z=0\) while its fluid vorticity \(Z_z\) is non-zero. Studies that infer changes in wave character from maps of the curl of the displacement should distinguish between \(\nabla\times\vect\xi\) and \(\nabla\times\vect v'\). This applies, for instance, to forward-modeled Doppler or non-thermal-line-width diagnostics of flowing spicules and prominence threads.

For coronal loops with \(v_z\ll v_A\) the point \(\Omega=0\) does not exist for Alfv\'enic waves, so the primary mechanism for \(S_z=0\) is inactive. In this regime, the diagnostics based on \(\nabla\times\vect\xi\) \citep{Goossens2012,Goossens2019} remain approximately valid. For a magnetic pore with \(v_{z,i}\sim0.7\,v_{A,i}\) \citep{Grant2015}, however, the two quantities can differ qualitatively.

The two propagation directions are not equivalent in a flowing equilibrium, as illustrated by Fig.~\ref{fig:fwd_bwd}. For forward waves, \(\Omega_+\) crosses zero at \(r_c\), producing the non-trivial kinematic result that \(S_z=0\) while \(Z_z\neq0\). For backward waves, \(\Omega_->0\) everywhere, so no \(r_c\) exists and neither mechanism for \(S_z=0\) is active. Beyond this kinematic asymmetry, the two directions also differ dynamically: the resonant damping rate scales with \(|Q'(r_A)|\). As \(Q'(r_A)\to 0\), the simple-resonance formula fails and the singularity strengthens. The mode then approaches the edge of the Doppler-shifted continuum, just beyond which the resonant damping ceases \citep{Tirry1998}. The size and sign of this effect depend on the profiles and on the propagation direction \citep{Terradas2010,Bahari2020,Sadeghi2021}. It is important to emphasize that, unlike the true singularity at the Alfv\'en resonance \(r_A\) where \(Q=0\), the secondary radius where \(g(r)=0\) is merely a zero of \(Q'(r)\). At this secondary radius, \(S_z\) vanishes, but the governing equation remains completely regular.

Resonant absorption can also drive a secondary KH instability at the loop boundary due to wave-induced shear flows \citep[e.g.,][]{Terradas2008,Soler2010,Antolin2014,Antolin2019}. The instability originates from the fast spatial variation of \(\xi_\varphi\) across the resonant surface, which produces a strong localized velocity shear \citep{Sakurai1991,Goossens1995}. That instability is driven by the wave itself and is superposed on the equilibrium. In contrast, the thresholds of Sec.~\ref{sec:dispersion} (Eqs.~\ref{eq:Uc}--\ref{eq:UKH}) describe the amplitude-independent stability of the background flow. Specifically, flows exceeding the threshold \(U_c\) can support negative-energy waves that drive the resonant flow instability (RFI) in a dissipative plasma \citep{Andries2001}, while \(U_{KH}\) marks the onset of the Kelvin--Helmholtz instability for the equilibrium flow.

Section~\ref{sec:governing} shows that $\Omega=0$ is a regular point of the linear, ideal MHD wave equation, in contrast to the singular critical layer of the classical Rayleigh equation. Whether this persists in a nonlinear or resistive treatment remains open.

We assumed a straight, untwisted tube with a field-aligned flow. With twist or azimuthal flow, the field-aligned direction no longer coincides with \(z\), and \(\vect Z\) and \(\vect S\) contain additional terms with \(B_{\varphi}\), \(v_{\varphi}\) and their derivatives \citep{Skirvin2024}. Curvature adds further terms \citep{Ruderman2004,VanDoorsselaere2004}. The conditions for \(S_\parallel=0\) derived here do not carry over to these cases without a new derivation.

Our parametric study establishes two additional robust features of the secondary \(S_z=0\) mechanism. First, the onset threshold \(F=2(\rho_i+\rho_e)/(\rho_i-\rho_e)\) is independent of the flow amplitude and depends only on the relative widths of the density and flow layers. Second, the activation pattern is preserved across different smooth monotonic profile shapes (sine, hyperbolic tangent, and error function), as demonstrated in Fig.~\ref{fig:profile_shapes}, although the exact onset threshold near \(l_v=l_\rho\) is mildly shape-dependent. Furthermore, the residual vorticity \(|Z_z(r_c)|/\max|Z_z|\) depends sensitively on the density contrast (Table~\ref{tab:contrast}): for a fixed Alfv\'enic Mach number, it drops from \(0.999\) at \(\rho_i/\rho_e=1.5\) to \(0.272\) at \(\rho_i/\rho_e=10\), as \(r_c\) approaches the edge of the flow layer where the local shear decreases. In all cases, \(S_z\) vanishes at \(r_c\) while \(Z_z\) remains non-zero.

In summary, the loss of Alfv\'enicity in a no-flow plasma can be suppressed when a flow is present, because the parallel vorticity remains non-zero at the position where \(S_z=(\nabla\times\vect\xi)_z=0\). The point \(\Omega=0\) is a regular point of the governing equation. A second radius with \(S_z=0\) exists when \(g(r)\) has a root in the layer. Diagnostics of Alfv\'enic wave character in flowing structures, such as spicules, prominence threads and magnetic pores, must therefore use \(\nabla\times\vect v'\) and not \(\nabla\times\vect\xi\).

\section*{Acknowledgments}
M.S. is grateful to Prof. T. Van Doorsselaere for hiring him as a postdoc at KU Leuven, where most of this work was done. The research leading to these results has received funding from the European Research Council (ERC) under the European Union's Horizon 2020 research and innovation programme (grant agreement No. 724326), and from the C1 grant TRACEspace of Internal Funds KU Leuven.

\bibliographystyle{aa}

\end{document}